\documentclass[acmlarge, nonacm]{acmart}
\usepackage{xcolor}
\definecolor{BurntOrange}{cmyk}{0,0.51,1,0}
\definecolor{Maroon}{cmyk}{0,0.87,0.68,0.32}
\definecolor{BrickRed}{cmyk}{0,0.89,0.94,0.28}
\definecolor{Red}{cmyk}{0,1,1,0}
\definecolor{Orchid}{cmyk}{0.32,0.64,0,0}
\definecolor{RoyalBlue}{cmyk}{1,0.50,0,0}
\definecolor{TealBlue}{cmyk}{0.86,0,0.34,0.02}
\definecolor{ForestGreen}{cmyk}{0.91,0,0.88,0.12}
\definecolor{OliveGreen}{cmyk}{0.64,0,0.95,0.40}
\definecolor{Brown}{cmyk}{0,0.81,1,0.60}
\usepackage{subcaption}\usepackage{placeins}\usepackage{float}\usepackage{tabularx}

\AtBeginDocument{%
  }

\newcommand\Tstrut{\rule{0pt}{3ex}}
\newcommand\Bstrut{\rule[-1.5ex]{0pt}{0pt}}

\usepackage{longtable}

\begin{document}

\title{Machine Learning for Type 2 Diabetes Classification using Free-Living Continuous Glucose Monitoring}

\author{Ian Henriques}
\email{ih2422@princeton.edu}
\orcid{0009-0007-3756-9734}
\ifdefined\correspondingauthor
  \correspondingauthor
\else
  \authornote{Corresponding author.}
\fi
\affiliation{%
  \institution{Princeton University}
  \city{Princeton}
  \state{New Jersey}
  \country{USA}
}

\author{Sarvesh Relekar}
\email{sarvesh@neutigers.com}
\orcid{0009-0005-7377-7843}

\author{Adel Laoui}
\email{adel@neutigers.com}

\author{Lynda El-Hassar}
\email{lynda@neutigers.com}
\orcid{0009-0004-9502-6840}

\author{Denis Walrave}
\email{denis@neutigers.com}

\author{Shayan Hassantabar}
\email{shayan@neutigers.com}
\orcid{0000-0003-4297-2097}

\author{Vishu Ghanakota}
\email{vishu@neutigers.com}

\affiliation{%
  \institution{NeuTigers, Inc.}
  \city{Brooklyn}
  \state{New York}
  \country{USA}
}

\author{Samir Louafi}
\email{s.louafi@issgroupfrance.com}

\author{Moncef Kimouche}
\email{moncef.kimouche@ciconstantine.com}

\affiliation{%
  \institution{Clinic International Constantine}
  \city{El Khroub}
  \country{Algeria}}

\author{Mohamed Zerguine}
\email{mohamed.zerguine@aphp.fr}

\author{Emmanuel Cosson}
\email{emmanuel.cosson@aphp.fr}
\orcid{0000-0002-8785-3385}
\affiliation{%
  \institution{AP-HP Avicenne}
  \city{Bobigny}
  \country{France}}

\author{Niraj K. Jha}
\orcid{0000-0002-1539-0369}
\affiliation{
  \institution{Princeton University}
  \city{Princeton}
  \state{New Jersey}
  \country{USA}}

\renewcommand{\shortauthors}{Henriques et al.}

\begin{abstract}
Continuous glucose monitoring (CGM) captures glucose dynamics during daily activities, offering an opportunity for diabetes classification outside the laboratory. We pair a convolutional neural network (CNN) learning from raw glucose windows with a differentiable logic network (DLN) supplying explicit rules alongside agreeing predictions. We evaluate clinically assigned type 2 diabetes (T2D) classification using free-living recordings from 549 development participants and independent external cohorts in France/Algeria (146) and the USA (84). Patient-level evaluation aggregates non-overlapping windows, with calibration fitted on validation patients. Clinical labels use fasting plasma glucose, glycated hemoglobin, and oral glucose tolerance testing (OGTT). The 13,289-parameter CNN achieves accuracies of 92.9\%, 87.7\%, and 90.5\% internally, in France/Algeria, and in the USA, respectively. External sensitivities are 62.5\% and 66.7\%, with specificities of 97.2\% and 100\%. A simplified DLN using time above range alone achieves corresponding accuracies of 92.9\%, 87.0\%, and 88.1\%. Three-seed experiments show no consistent external accuracy advantage from dense training overlap, whereas models trained with longer inputs generally show higher external sensitivity. A separate analysis examines classification when OGTT is omitted from the labels. These comparisons show how model choice, input length, and labeling affect CGM classification.
\end{abstract}


\settopmatter{printacmref=false}
\setcopyright{none}
\renewcommand\footnotetextcopyrightpermission[1]{}
\pagestyle{plain}
\maketitle

\newpage

\section{Introduction}

Glucose in the bloodstream is regulated by the endocrine system through opposing actions of insulin and glucagon~\cite{holst2017insulin}. Disruptions of this balance are associated with type 2 diabetes (T2D), a metabolic disease marked by elevated glucose levels and impaired glucose tolerance~\cite{ojha2019current,singh2025type}. Continuous glucose monitors (CGMs) repeatedly measure glucose during daily activities, capturing patterns beyond isolated measurements~\cite{poolsup2013systematic,freckmann2020basics}.

Laboratory tests, including fasting plasma glucose (FPG), glycated hemoglobin (A1c), and oral glucose tolerance testing (OGTT), provide our diagnostic reference. A CGM captures complementary information outside the laboratory: glucose patterns over several days of ordinary meals and daily activities. We investigate how much clinically assigned T2D status can be recovered from these recordings, and how classification depends on glucose representation, input length, and the diagnostic reference.

Prior approaches use glucose thresholds, summary statistics, or learned representations to characterize glycemic patterns~\cite{hall2018glucotypes,rodbard2023continuous,yapanis2022complications,lu2025pretrained}. A CNN learns temporal patterns from the glucose sequence. A differentiable logic network (DLN) \citep{yue2024learning} learns explicit conditions on metrics from the same recording, such as time above range and glucose variability. We train both to classify T2D. Our \textit{dual-model inference framework} pairs the CNN's probability and predicted class with the DLN's rule when their classes agree; otherwise, it returns the CNN output alone. This supplies a glucose-based rationale alongside agreeing predictions.

We evaluate this framework on CGM recordings collected under free-living conditions, without restrictions on meals or medication. A later France + Algeria cohort and a separately collected USA cohort let us examine the same fitted predictors beyond the development sample, including changes in sensitivity, calibration, and model agreement. Matched controls based on mean glucose, time above range, and standard deviation examine the predictive contribution of individual glucose summaries.

Participants contributed approximately 6-7 days of CGM data. All primary models use the same 96-reading windows (24 hours at nominal sampling, with 15 minutes between readings). Evaluation combines non-overlapping windows into one equally weighted patient score.

FPG, A1c, and OGTT characterize different aspects of glucose regulation. We, therefore, also examine how omitting OGTT changes the clinical classification target for the same external recordings.

Our main contributions can be summarized as follows:
\begingroup
\begin{itemize}
    \renewcommand{\labelitemi}{---}
    \item We assemble free-living CGM recordings with clinically assigned non-diabetic (\textbf{\textcolor{blue}{ND}}), prediabetic (\textbf{\textcolor{ForestGreen}{PD}}), and \textbf{\textcolor{red}{T2D}} labels. The binary analysis includes 549 development participants and independent evaluation cohorts of 146 participants in France and Algeria and 84 in the USA.
    \item We pair a 13,289-parameter CNN with a DLN trained on seven glucose metrics. The simplified DLN rules use one metric under standard labels and two under reduced labels, providing compact conditions that accompany agreeing CNN predictions.
    \item We evaluate single-window and multi-window predictions at the patient level, examining calibration, agreement, and shared errors across all three test cohorts.
    \item We compare raw-signal classification with mean-glucose, time-above-range, and standard-deviation controls on the same patients. Three-seed experiments show no consistent external accuracy advantage from dense training overlap and higher external sensitivity in models trained with longer inputs.
    \item We examine reduced labels excluding OGTT in a separate analysis, and assess ND-versus-PD classification under both labeling schemes.
\end{itemize}
\endgroup

\section{Related Work}

Next, we discuss related work.

\subsection{Diagnostic Laboratory Tests}

The American Diabetes Association (ADA) recognizes FPG, A1c, and OGTT for diagnosis~\cite{american20242}. The International Diabetes Federation (IDF) also recommends measuring glucose one hour after drinking a standardized glucose solution~\cite{bergman2024international}. FPG measures fasting plasma glucose; OGTT measures the response to the glucose drink. A1c measures glycated hemoglobin, reflecting glycemic exposure over 2-3 months~\cite{american20242,nathan2007relationship}.
These tests capture different aspects of glucose regulation and can identify different patient groups~\cite{american20242}. FPG and A1c are commonly used without the controlled challenge provided by OGTT. CGMs complement these assessments with repeated interstitial glucose measurements during daily activities~\cite{freckmann2020basics}, motivating research on how free-living patterns relate to laboratory-defined diabetes status.

\subsection{Glucose Levels and Summary Metrics}\label{summary}

A CGM reveals glucose fluctuations that may be missed by sparse sampling. Hall et~al.~\cite{hall2018glucotypes} group glucose patterns into low-, moderate-, and severe-variability \textit{glucotypes}, identifying heterogeneity within traditional diagnostic categories. Their findings motivate consideration of both glucose levels and variability.

Summary metrics provide a concise description of these patterns. One widely used metric is mean glucose (\textbf{\textcolor{Maroon}{MG}}), which captures the average glucose level. A second class quantifies time spent in glucose ranges: time above range (\textbf{\textcolor{Maroon}{TAR}}), time in range (\textbf{\textcolor{Maroon}{TIR}}), and time below range (\textbf{\textcolor{Maroon}{TBR}}) describe the fractions of readings above 180 mg/dL, within 70-180 mg/dL, and below 70 mg/dL, respectively~\cite{battelino2019clinical,bergenstal2018glucose}. A third class captures glycemic variability through \textbf{\textcolor{Maroon}{MAGE}} (mean amplitude of glycemic excursions), \textbf{\textcolor{Maroon}{SD}} (standard deviation of glucose), and \textbf{\textcolor{Maroon}{CV}} (coefficient of variation, defined as \textbf{\textcolor{Maroon}{SD}} divided by \textbf{\textcolor{Maroon}{MG}})~\cite{zahalka2024continuous}. Studies relating these metrics to metabolic status provide a basis for glucose-based classification~\cite{rama2025continuous,wang2025maximal}.

\subsection{Machine Learning with CGM Data}

Supervised models use glucose summaries to predict clinical categories. Acciaroli et~al.~\cite{acciaroli2018classification} classify healthy, impaired-glucose-tolerance, and T2D participants using glucose variability indices and participant-level cross-validation. Cichosz et~al.~\cite{cichosz2025stability} pool five studies to classify prediabetes and dysglycemia using summary metrics, with a participant-level holdout and SHAP (SHapley Additive exPlanations) explanations~\cite{lundberg2017unified}.

Metwally et~al.~\cite{metwally2025prediction} predict metabolic subphenotypes from glucose-curve features, including independent validation with at-home OGTT measurements. Home collection retains a standardized glucose challenge. Beyond engineered features, CGMFormer~\cite{lu2025pretrained} and GluFormer~\cite{lutsker2026gluformer} learn transferable CGM representations through transformer pretraining, with evaluation across datasets and metabolic tasks.

\begin{table}[ht]
\centering\small
\renewcommand{\arraystretch}{1.2}\setlength{\tabcolsep}{2pt}
\newcommand{\featureyes}{\textcolor{ForestGreen!80!black}{$\checkmark$}}
\begin{tabularx}{\linewidth}{@{}>{\raggedright\arraybackslash}p{0.18\linewidth}>{\centering\arraybackslash}p{0.12\linewidth}*{6}{>{\centering\arraybackslash}X}>{\centering\arraybackslash}p{0.12\linewidth}@{}}
\toprule
\textbf{Approach} & \textbf{Free-Living Input} & \textbf{External Cohort} & \textbf{Deep Models} & \textbf{Metric Models} & \textbf{Input Analysis} & \textbf{Label Analysis} & \textbf{Paired Errors} & \textbf{Patient Calibration} \\
\midrule
Acciaroli et~al.~\cite{acciaroli2018classification} & \featureyes & --- & --- & \featureyes & --- & --- & --- & --- \\
Cichosz et~al.~\cite{cichosz2025stability} & \featureyes & --- & --- & \featureyes & --- & --- & --- & --- \\
Metwally et~al.~\cite{metwally2025prediction} & --- & \featureyes & --- & \featureyes & \featureyes & --- & --- & --- \\
CGMFormer~\cite{lu2025pretrained} & \featureyes & \featureyes & \featureyes & --- & \featureyes & --- & --- & --- \\
GluFormer~\cite{lutsker2026gluformer} & \featureyes & \featureyes & \featureyes & --- & \featureyes & --- & --- & --- \Bstrut \\
\hline
\Tstrut\textbf{This Study} & \featureyes & \featureyes & \featureyes & \featureyes & \featureyes & \featureyes & \featureyes & \featureyes \\
\bottomrule
\end{tabularx}
\caption{\sf Features of glucose-based learning approaches. \featureyes: reported; ---: not reported. Model columns cover proposed predictors, excluding comparison baselines; other columns cover evaluation. Metric models use glucose summaries or curve features. Input analysis varies length, sampling, or acquisition; label analysis varies the diagnostic reference. Paired errors denotes agreement and shared mistakes; patient calibration concerns probabilities.}
\label{tab:method-context}
\end{table}

Table~\ref{tab:method-context} summarizes these complementary approaches. Building on this literature, our study pairs a compact CNN with explicit glucose-based DLN rules for classification from free-living recordings. We examine their predictions, calibration, and shared errors across independent cohorts, alongside the effects of input length and diagnostic reference. This connects probabilistic and symbolic outputs within a common patient-level evaluation.

\section{Method}

We describe our methodology in detail next.

\subsection{Framework Overview}

\begin{figure}[H]
    \centering
    \includegraphics[width=0.93\textwidth]{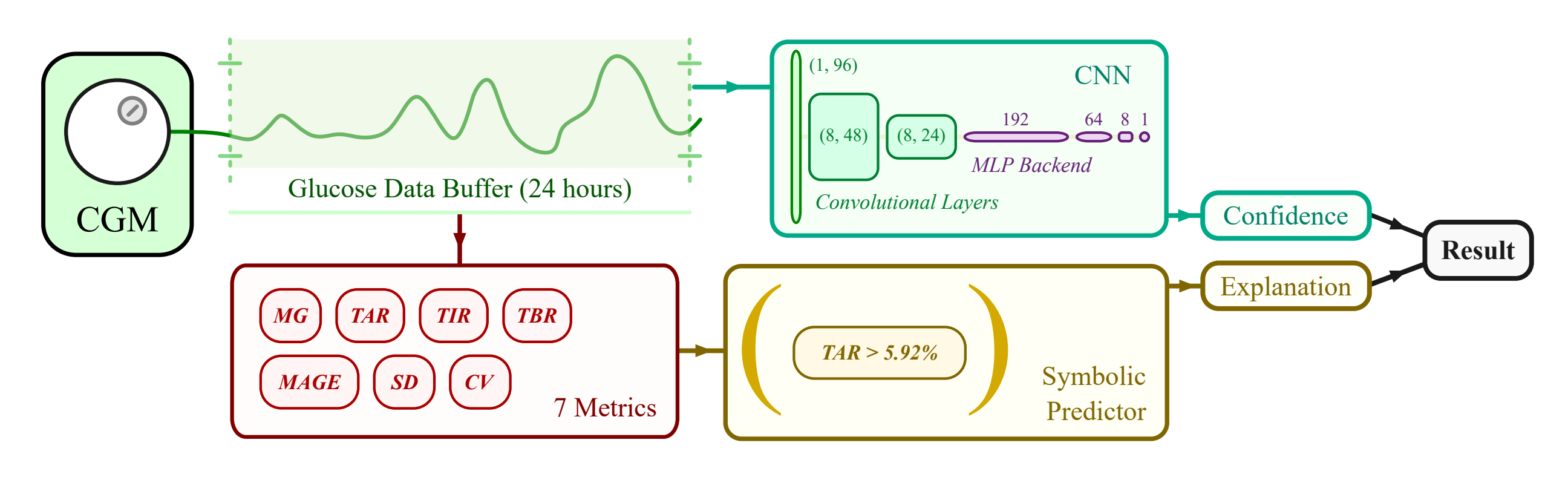}
    \caption{\sf An overview of our proposed dual-model inference framework. \textbf{\textcolor{ForestGreen!80!black}{Convolutional layers}} encode glucose windows for an \textbf{\textcolor{Orchid}{multilayer perceptron (MLP) backend}}, whereas a \textbf{\textcolor{yellow!50!Brown}{simplified DLN}} provides a rule-based rationale. The symbolic branch illustrates the standard-label TAR rule. The rationale is displayed when the two predicted classes agree; otherwise, only the CNN output is retained. Patient-level output combines non-overlapping windows, as described in Section~\ref{sec:patient-aggregation}.}
    \label{fig:inference}
    \Description[Framework with a CGM input feeding a convolutional network and a separate branch based on glucose summary metrics.]{Framework with a CGM input feeding a convolutional network and a separate branch based on glucose summary metrics.}
\end{figure}

Fig.~\ref{fig:inference} shows the two parallel branches of the framework. The \textbf{\textcolor{ForestGreen!80!black}{CNN branch}} takes a glucose window as input and produces a T2D probability. The \textbf{\textcolor{yellow!50!Brown}{symbolic branch}} calculates CGM metrics from the same window and applies a simplified DLN rule~\cite{yue2024learning}. In the dual-model output, the CNN is the primary classifier and an agreeing DLN prediction supplies a rule-based rationale.

Both branches aggregate complete, non-overlapping windows into one decision per patient. The procedures below define patient aggregation and calibration for comparing accuracy, agreement, and shared errors.

\subsection{CGM Data Collection and Study Labels}

We collect approximately 6-7 days of free-living CGM data per participant using Abbott FreeStyle Libre 3 devices and smartphone logging. Enrollment and laboratory testing are managed through CIC in Algeria and AP-HP Avicenne in France, following the decentralized study approach used in SweetDeep~\cite{henriques2025sweetdeep}. Some participants provided smartwatch data for SweetDeep and CGM recordings for this study. The independent France + Algeria cohort contains 146 participants and is collected six months after the development cohort. The USA cohort, collected in collaboration with Samsung Research, contains 84 participants.

FPG, OGTT, and A1c assessments are obtained at enrollment and study completion to derive and verify the clinical labels in all three cohorts. Clinical teams assign ND, PD, and T2D status. Standard labeling uses FPG $\vee$ A1c $\vee$ OGTT; reduced labeling uses FPG $\vee$ A1c. Both binary tasks distinguish T2D from the combined ND and PD group. The separate ND/PD task retains those clinical classes after excluding T2D. All analyses use the fixed study labels; neither CGM measurements nor medication records redefine the reference classes.

The cited diagnostic references define T2D-range FPG as $\geq126$ mg/dL and A1c as $\geq6.5\%$. The ADA two-hour OGTT threshold is $\geq200$ mg/dL~\cite{american20242}, whereas the IDF one-hour threshold is $\geq209$ mg/dL~\cite{bergman2024international}. Each OGTT threshold applies to its specified sampling time. The study team confirms the diagnostic thresholds and assessment timing. Analyses use the final clinical assignments; the labeling notation summarizes the tests used rather than a reconstruction of every adjudication decision.

Glucose values are rounded to integer mg/dL and stored with local timestamps on the phone before transfer to study servers in Europe and the USA. The model inputs use exported readings at a nominal 15-minute interval. This interval describes the exported sequence, rather than the device's native sensing frequency.

Medication records identify diabetes medication use in 117 of 549 development participants and 14 of 146 France + Algeria participants. Under standard labels, these include 104 of 138 and 12 of 40 T2D participants, respectively. Recorded diabetes medication use identifies prior diagnosis according to the study records. Records indicate no medication use for 291 development and 125 France + Algeria participants. Meals and medication are unrestricted. The records contain no meal timing or frequency information.

In development, mean age is $45.9\pm13.6$ years (mean $\pm$ SD), with 338 female and 211 male participants. In France + Algeria, mean age is $44.4\pm13.3$ years, with 107 female and 39 male participants.

We use External Test (Fra + Alg) and External Test (USA) to identify the independent evaluation sets collected in France + Algeria and the USA, respectively.

\subsection{Dataset Creation and Partitioning}

The binary analysis includes 549 development participants under each labeling scheme. Table~\ref{tab:cohorts} reports the actual analysis denominators. The primary standard-label partitions contain 383 training, 53 validation, and 113 test patients. Reduced-label results are reported separately in Section~\ref{sec:reduced}. No patient appears in more than one partition or cohort within a labeling scheme.

\begin{table}[H]\centering\normalsize
\renewcommand{\arraystretch}{1.3}\setlength{\tabcolsep}{5pt}
\begin{tabular}{lccc}
\toprule
\textbf{Partition / Cohort} & \textbf{Patients} & \textbf{\textcolor{red}{T2D}} & \textbf{\textcolor{TealBlue!80!black}{Non-T2D}} \\
\midrule
Train & 383 & 96 & 287 \\
Validation & 53 & 13 & 40 \\
Test & 113 & 29 & 84 \\
External Test (Fra + Alg) & 146 & 40 & 106 \\
External Test (USA) & 84 & 24 & 60 \\
\bottomrule\end{tabular}
\caption{\sf Patient counts under standard labeling. Non-T2D combines ND and PD. Independent external test cohorts are collected in France + Algeria and the USA.}
\label{tab:cohorts}
\end{table}

\textbf{Input checks.} Window construction requires timestamps and glucose values with at least 96 readings per participant. Stored reading order is preserved, without interpolation, resampling, or smoothing. Before evaluation, the frozen arrays are checked for finite, positive glucose values, consistent binary patient labels, and agreement with saved source hashes. Invalid arrays stop evaluation rather than silently removing patients. Missing time intervals are not filled; a complete 96-reading block need not be an uninterrupted day.

\textbf{Training windows.} The preprocessing constructs 96-reading windows at a one-reading stride for training. At the nominal 15-minute sampling interval, each window covers 24 hours of sampling bins. Adjacent training windows share 95 readings. Every window inherits its patient's binary label, with ND and PD combined as the negative, \textbf{\textcolor{TealBlue!80!black}{non-T2D}} class. Patient partitions are fixed throughout the experiments. We load the saved patient assignments before creating windows, preserving approximately 70/10/20\% training/validation/test proportions within each labeling scheme. All windows from a participant remain in their assigned partition.

\textbf{Evaluation windows.} For final evaluation and patient calibration, we select complete windows starting at reading positions 0, 96, 192, and so on within each patient's stored sequence. These windows do not share any readings. Any incomplete trailing block is omitted and all patients are retained. The same selection is used for the CNN and controls. This rule is applied to both labeling schemes and the ND/PD task, including validation patients used for temperature fitting. Training and checkpoint selection remain separate from this final evaluation.

Window construction preserves stored row order. We check full timestamps against the glucose sequences for 396 standard-label validation and evaluation patients. Matching sources are available for all 53 validation patients, 112 of 113 internal-test patients, and all 146 France + Algeria patients. The searched archive contains no matching source for the remaining internal-test patient or the 84 USA patients. All 311 matched recordings contain a contiguous 96-reading segment, but 16 also contain gaps longer than 15 minutes. Non-overlapping blocks, therefore, do not guarantee uninterrupted days. The primary evaluation uses the available multi-day recordings, rather than only the first valid day.

\subsection{Reduced Labeling}\label{sec:reduced-methods}

OGTT is not always used in clinical diabetes assessment; FPG and A1c can provide the diagnostic basis~\cite{american20242}. We include reduced labeling to evaluate CGM classification against this reference when OGTT is omitted. OGTT measures the response to a standardized glucose challenge, whereas FPG and A1c characterize fasting glucose and longer-term glycemic exposure, respectively~\cite{american20242,nathan2007relationship}. Our free-living recordings capture glucose patterns under ordinary meals and activities. Cichosz et~al.~\cite{cichosz2025stability} also identify alternative diagnostic definitions as a useful sensitivity analysis for CGM classification.

The reduced scheme, therefore, uses FPG $\vee$ A1c, omitting OGTT. The external participants remain the same, but the positive class changes with the reference definition. This analysis uses its own development split and fitted model; Table~\ref{tab:cohorts-reduced} gives the cohort counts. We apply the same non-overlapping evaluation windows, patient aggregation, 0.5 decision threshold, and uncertainty procedures as in the primary analysis.

\subsection{CNN Architecture and Training}\label{cnn_arch}

We use a coarse grid search with candidate convolutional channel counts and MLP hidden-layer widths of 1, 8, and 64, and convolutional kernel sizes of 1, 3, 5, and 7.

\textbf{Convolutional encoder.} The Raw CNN uses two convolutional blocks with eight output channels, kernel size 5, padding 2, batch normalization, rectified linear unit (ReLU) activations, and max pooling with width 2. The second block includes channel dropout with probability 0.05. Each 96-reading input yields 192 flattened features.

\textbf{MLP backend.} The MLP backend has widths 192, 64, 8, and 1, with ReLU activations and dropout of 0.2 in the hidden layers. The output logit is converted to a probability with the sigmoid function. Glucose inputs are divided by 400 before inference. The Raw model uses no time-of-day or summary-metric conditioning.

\textbf{Training.} The primary standard-label and reduced-label CNNs each contain 13,289 trainable parameters. We use seed 42, Adam~\cite{kingma2014adam} with learning rate 0.001, shuffled batches of 128 windows, and a maximum of 50 epochs. Binary cross-entropy weights positive windows by the training-window negative-to-positive count ratio. Training is, therefore, window-weighted, whereas evaluation weights patients equally.

Validation loss is monitored after each epoch. Training stops once five epochs in all fail to improve the lowest validation loss observed so far. The primary models use the weights at termination: epoch 10 for standard labels and epoch 6 for reduced labels. The separate seed, training-overlap, and input-length experiments restore the minimum-validation-loss checkpoint; their results characterize that training procedure.

\subsection{Patient Aggregation and Calibration}\label{sec:patient-aggregation}

For patient $i$, let $W_i$ denote the number of evaluation windows, $j$ index those windows, and $z_{ij}$ denote the CNN logit for window $j$. The sigmoid function is $\sigma(z)=1/(1+e^{-z})$. The raw patient score is
\begin{equation}
q_i=\frac{1}{W_i}\sum_{j=1}^{W_i}\sigma(z_{ij}).
\end{equation}
Each patient contributes one score and one label to evaluation. A score of at least 0.5 is classified as T2D; otherwise, it is classified as non-T2D, which includes both ND and PD. This threshold is fixed and is not optimized using test or external outcomes.

\textbf{Patient calibration.} We use temperature scaling~\cite{guo2017calibration} to adjust the confidence of the averaged patient probability. Averaging precedes calibration. Hence, the fitted transform operates on the same unit used for evaluation. A separate positive temperature $T_p$ is fitted for each labeling scheme by minimizing binary negative log-likelihood over the raw scores of validation patients. The fitted score is $q_i^{(p)}=\sigma(\operatorname{logit}(q_i)/T_p)$, where $\operatorname{logit}(q)=\log(q/(1-q))$ maps a probability to log-odds. Optimization bounds are $\log T_p\in[-5,5]$; probabilities are clipped to $[10^{-7},1-10^{-7}]$ for the logit. The identity transform is retained if fitting does not improve validation loss. The fitted temperature is then fixed for all held-out cohorts.

Positive patient temperature scaling preserves the 0.5 classification boundary and ranking, but it need not improve calibration in another cohort. We report both raw and patient-calibrated scores without choosing between them using test performance.

\textbf{Single-window comparison.} We also evaluate the first stored 96-reading window (index 0) from each patient, chosen without using labels or predictions. The single-window and multi-window evaluations use the same frozen CNN, DLN rule, patient partitions, and 0.5 threshold. A separate temperature is fitted using first-window probabilities from validation patients; multi-window calibration is unchanged. Each evaluation, therefore, gives one equally weighted prediction per patient. We report Wilson intervals~\cite{wilson1927probable}, paired patient-bootstrap differences, and exact McNemar tests~\cite{mcnemar1947note} with Holm adjustment~\cite{holm1979simple} across the 12 CNN/DLN accuracy comparisons (three cohorts and two label schemes). This comparison is separate from the retrained input-length analysis.

\subsection{Evaluation Metrics and Uncertainty}

We report patient-level accuracy, sensitivity, specificity, macro-F1, and receiver-operating characteristic (ROC) area under the curve (AUC), together with true positive (TP), false negative (FN), true negative (TN), and false positive (FP) counts. Positive predictive value (PPV) is given by $\mathrm{TP}/(\mathrm{TP}+\mathrm{FP})$ and negative predictive value (NPV) by $\mathrm{TN}/(\mathrm{TN}+\mathrm{FN})$. Macro-F1 is the unweighted mean of the two class-specific F1 scores, each the harmonic mean of precision and recall. The observed predictive values reflect each study cohort's class composition and should not be transferred directly to a population with a different T2D prevalence.

We use 95\% Wilson intervals for accuracy, sensitivity, specificity, PPV, and NPV. For AUC and macro-F1, we use 2,000 patient bootstrap replicates, stratified by label, with a separate bootstrap generator seeded at 1234. No windows are resampled as independent subjects. These intervals are conditional on the fitted model and calibration transform; they do not capture training-seed variability or uncertainty in the fitted temperature. The class-stratified bootstrap also conditions on the observed class counts.

Calibration is assessed using expected calibration error (ECE), with ten approximately equal-count probability bins. Quantile bins reduce sparse or empty bins when patient probabilities cluster near 0 or 1, giving the plotted estimates more comparable patient counts than equal-width bins. Patients are assigned to a bin using their mean window probability $q_i$, or its patient-calibrated value $q_i^{(p)}$. Within each bin, we compare the mean of these patient scores with the observed fraction of T2D patients, and weight the absolute difference by the fraction of patients in that bin. Each patient therefore contributes equally, regardless of their number of windows. This measures calibration of the T2D probability, rather than confidence in whichever class is predicted. Reliability plots use the same patient scores and bins. Bin boundaries are empirical score quantiles, computed separately for each cohort and score variant without using outcomes. Bins include their upper boundary; the first also includes its lower boundary. Identical scores stay together; duplicate boundaries are removed. ECE depends on binning and sample size; a low value does not establish clinical reliability.

We also compute paired patient-bootstrap intervals for CNN-minus-control differences using the same 2,000 replicates, with exact population and label matching. Exact two-sided McNemar tests compare the counts of patients classified correctly by only the CNN or only the control; p-values are Holm-adjusted across the 24 comparisons. The difference intervals remain pointwise and the comparisons are exploratory.

\subsection{Matched Simple Controls and Symbolic Rules}

To evaluate the predictive performance of individual glucose summaries, we fit three one-feature controls using MG, TAR, or SD alone. For each patient, each feature is averaged over the same windows used by the CNN. A standardized one-feature logistic regression is fitted on training patients only, with inverse $L_2$ regularization strength $C=1$, a limited-memory Broyden-Fletcher-Goldfarb-Shanno (L-BFGS) solver~\cite{liu1989limited}, and one equally weighted training row per patient. Smaller $C$ values impose stronger regularization. No validation/test search selects its feature or regularization strength. The summaries follow the CNN's window coverage and weighting, which can differ from calculations over the full recording.

The six one-feature models are fitted on 383 standard-label or 382 reduced-label training patients, respectively. Their training features average overlapping windows; their fitted coefficients remain fixed. Evaluation features use the same non-overlapping blocks as the CNN. All held-out comparisons retain exactly the same patients and labels as the corresponding CNN evaluation.

\subsubsection{Differentiable Logic Networks}

We train a DLN~\cite{yue2024learning} for each labeling scheme using seven features extracted from each CGM window: \textbf{\textcolor{Maroon}{MG}}, \textbf{\textcolor{Maroon}{TAR}}, \textbf{\textcolor{Maroon}{TIR}}, \textbf{\textcolor{Maroon}{TBR}}, \textbf{\textcolor{Maroon}{MAGE}}, \textbf{\textcolor{Maroon}{SD}}, and \textbf{\textcolor{Maroon}{CV}}. DLN fitting pools the CNN training and validation partitions, giving 436 development patients under each labeling scheme; the internal and external test patients remain held out. Features are min-max scaled using the pooled fitting windows and the fitted transform is applied to test features.

Training uses seed 42, Adam with learning rate 0.001, shuffled batches of 128 windows, and 100 epochs. Cross-entropy class weights are $N/(2N_c)$, where $N_c$ is the number of fitting windows in class $c$ and $N$ is their total. The final trained state is used for discretization. Learned connections and logical operators are discretized, thresholds are mapped back to the original feature units, and the resulting expressions are simplified into a sum-of-products form using SymPy~\cite{meurer2017sympy}. Each DLN has logic-layer widths of 20 and 2, with 730 trainable parameters. Simplification uses the fitted feature ranges; evaluation applies the resulting fixed window rules. The reduced-label thresholds are displayed to two decimal places, whereas evaluation retains their full precision.

For patient $i$, let $d_{ij}\in\{0,1\}$ denote the simplified DLN rule's decision on window $j$. Its patient score is $s_i=W_i^{-1}\sum_{j=1}^{W_i}d_{ij}$, where the sum runs over all $W_i$ evaluation windows for that patient. Thus, $s_i$ is the fraction of windows classified as T2D. A score $s_i\geq0.5$ yields a T2D decision, including ties. This voting score summarizes the symbolic decisions and is distinct from the CNN's calibrated probability.

\subsection{Medication and Recording Continuity}

We examine CNN performance in three mutually exclusive groups: patients taking no medication, those with a recorded diabetes medication, and those with other or unresolved medication entries. Blank fields indicate no medication under the study's recording convention. Drug names are reviewed with spelling corrections confirmed by the study team. A diabetes-medication entry takes precedence over other drugs listed for the same patient. Medication records are available for all 113 internal-test and 146 France + Algeria patients under each labeling scheme; USA medication data are unavailable. We retain the fixed patient labels, model predictions, and decision threshold, and report subgroup class counts, FN, sensitivity, and specificity with Wilson intervals. Medication is not a model input.

We also assess recording continuity under standard labeling. Among patients with an unambiguous timestamped source matching the frozen glucose sequence, we retain only those whose entire exported recording has exactly 15 minutes between consecutive readings, with no duplicate or backward timestamps. This rule is applied without using labels or predictions. The analysis reuses the original patient predictions, calibration, and threshold; it does not select new windows or refit the model. USA chronology remains unmatched; hence, this restriction covers the internal and France + Algeria test sets. Recording continuity does not establish equal wear duration or verified fasting periods.

\section{Experimental Data and Results}\label{results}

The primary analysis uses standard labels (FPG $\vee$ A1c $\vee$ OGTT). We first report its patient-level classification, calibration, model comparisons, and rule agreement. Reduced-label results follow in Section~\ref{sec:reduced}.

\subsection{CNN Model Accuracies}

Standard-label internal-test accuracy is 92.9\%, with sensitivity 82.8\% and specificity 96.4\%. External sensitivity is 62.5\% in France + Algeria and 66.7\% in the USA, corresponding to 15/40 and 8/24 missed T2D patients. Table~\ref{tab:results-standard} shows this balance through confusion counts and patient intervals.

\begin{table}[H]\centering\normalsize
\renewcommand{\arraystretch}{1.3}\setlength{\tabcolsep}{5pt}
\begin{tabular}{lccc}
\toprule
\textbf{Metric} & \textbf{Test} & \textbf{External Test (Fra + Alg)} & \textbf{External Test (USA)} \\
\midrule
Patients & 113 & 146 & 84 \\
TP / FN & 24 / 5 & 25 / 15 & 16 / 8 \\
TN / FP & 81 / 3 & 103 / 3 & 60 / 0 \\
Accuracy (\%) & 92.9 [86.6, 96.4] & 87.7 [81.4, 92.1] & 90.5 [82.3, 95.1] \\
Sensitivity (\%) & 82.8 [65.5, 92.4] & 62.5 [47.0, 75.8] & 66.7 [46.7, 82.0] \\
Specificity (\%) & 96.4 [90.0, 98.8] & 97.2 [92.0, 99.0] & 100.0 [94.0, 100.0] \\
Macro-$\mathcal F_1$ (\%) & 90.5 [83.5, 96.5] & 82.7 [75.4, 89.1] & 86.9 [78.7, 93.8] \\
AUC & 0.971 [0.938, 0.993] & 0.872 [0.793, 0.943] & 0.958 [0.908, 0.992] \\
PPV (\%) & 88.9 [71.9, 96.1] & 89.3 [72.8, 96.3] & 100.0 [80.6, 100.0] \\
NPV (\%) & 94.2 [87.1, 97.5] & 87.3 [80.1, 92.1] & 88.2 [78.5, 93.9] \\
\bottomrule\end{tabular}
\caption{\sf Patient-level CNN results under standard labeling. Brackets give 95\% Wilson intervals for rates and patient-bootstrap intervals for macro-$\mathcal F_1$ and AUC. PPV and NPV refer to the observed cohort prevalence. Each patient has equal weight.}
\label{tab:results-standard}
\end{table}

Table~\ref{tab:prevalence-standard} illustrates how prevalence changes the interpretation of a prediction. Holding France + Algeria sensitivity and specificity fixed, projected PPV increases from 53.8\% at 5\% prevalence to 84.7\% at 20\%, whereas NPV decreases from 98.0\% to 91.2\%. These hypothetical scenarios use point estimates of both rates.

\begin{table}[H]\centering\normalsize
\renewcommand{\arraystretch}{1.3}\setlength{\tabcolsep}{5pt}
\begin{tabular}{ccc}
\toprule
\textbf{Prevalence (\%)} & \textbf{PPV (\%)} & \textbf{NPV (\%)} \\
\midrule
5 & 53.8 & 98.0 \\
10 & 71.0 & 95.9 \\
20 & 84.7 & 91.2 \\
\bottomrule\end{tabular}
\caption{\sf Predictive values at hypothetical prevalences, holding France + Algeria sensitivity and specificity fixed.}
\label{tab:prevalence-standard}
\end{table}

\subsection{CNN Model Calibration}

The temperature fitted on validation-patient scores is 0.9232. Being below 1, it slightly sharpens probabilities without changing class decisions. Table~\ref{tab:calibration-standard} shows lower internal-test ECE but external increases of 0.5 and 0.2 percentage points. Temperature fitting minimizes validation negative log-likelihood. Hence, it need not reduce binned ECE or improve calibration in other cohorts. The observed changes show no consistent benefit.

\begin{table}[H]\centering\normalsize
\renewcommand{\arraystretch}{1.3}\setlength{\tabcolsep}{5pt}
\begin{tabular}{lccc}
\toprule
\textbf{Metric} & \textbf{Test} & \textbf{External Test (Fra + Alg)} & \textbf{External Test (USA)} \\
\midrule
Raw ECE (\%) & 4.9 & 6.3 & 9.3 \\
Calibrated ECE (\%) & 4.0 & 6.8 & 9.5 \\
\bottomrule\end{tabular}
\caption{\sf Patient-level calibration under standard labeling. ECE measures probability calibration. Lower values are better.}
\label{tab:calibration-standard}
\end{table}

\begin{figure}[H]\centering
\includegraphics[width=209.22273pt,height=190.75374pt]{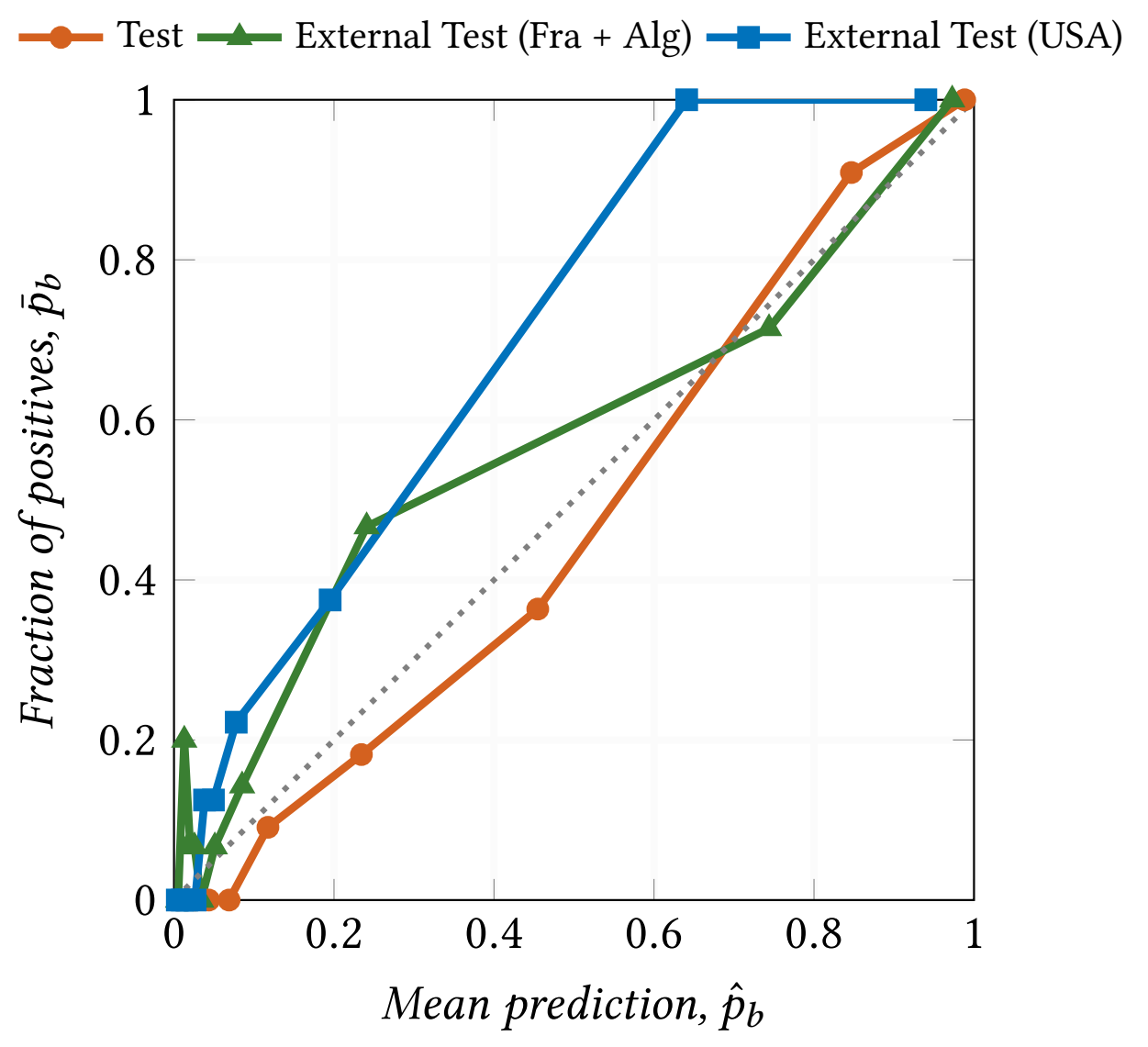}
\caption{\sf Calibration curves under standard labeling for \textcolor{BurntOrange!50!BrickRed}{Test}, \textcolor{OliveGreen}{External Test (France + Algeria)}, and \textcolor{RoyalBlue}{External Test (USA)}. Points closer to the dotted diagonal indicate better bin-wise calibration. Lines connect the ten ECE bin summaries.}
\label{fig:calibration-standard}
\Description[Observed T2D fraction versus mean calibrated patient probability for three evaluation cohorts. The diagonal represents perfect calibration.]{Observed T2D fraction versus mean calibrated patient probability for three evaluation cohorts. The diagonal represents perfect calibration.}\end{figure}

Fig.~\ref{fig:calibration-standard} shows the calibrated patient probabilities.

\subsection{CNN Model Comparisons}

The trained standard-label DLN simplifies to \textbf{\textcolor{Maroon}{TAR}} $>5.92\%$. Although training uses all seven features, the simplified expression depends only on time above range.

Table~\ref{tab:controls-standard} compares three ways to represent the same recordings: raw glucose sequences, individual summary metrics, and learned symbolic rules. The CNN and simplified DLN both achieve 92.9\% internal-test accuracy. Internally, TAR-only AUC is 0.974 and CNN AUC is 0.971. The CNN has higher external sensitivity at the specified thresholds, whereas the sensitivity-specificity trade-off and AUC ordering vary by cohort. Thus, model choice involves both the form of the output and its operating characteristics.

\begingroup\normalsize
\renewcommand{\arraystretch}{1.1}\setlength{\tabcolsep}{5pt}
\setlength{\LTcapwidth}{\textwidth}
\begin{longtable}{lccccc}
\multicolumn{6}{c}{\tablename\ \thetable. Patient-level model comparisons (standard labels)} \\
\toprule
\textbf{Model} & \textbf{Accuracy} & \textbf{Sensitivity} & \textbf{Specificity} & \textbf{Macro-$\mathcal F_1$} & \textbf{AUC} \\
\midrule\endfirsthead
\multicolumn{6}{c}{\tablename\ \thetable\ (continued)} \\
\toprule
\textbf{Model} & \textbf{Accuracy} & \textbf{Sensitivity} & \textbf{Specificity} & \textbf{Macro-$\mathcal F_1$} & \textbf{AUC} \\
\midrule\endhead
\endfoot\endlastfoot
\multicolumn{6}{c}{\textbf{Test}} \\*
Raw CNN & 92.9 & 82.8 [65.5, 92.4] & 96.4 [90.0, 98.8] & 90.5 & 0.971 \\*
MG Only & 92.0 & 72.4 [54.3, 85.3] & 98.8 [93.6, 99.8] & 88.6 & 0.948 \\*
TAR Only & 91.2 & 65.5 [47.3, 80.1] & 100.0 [95.6, 100.0] & 86.8 & 0.974 \\*
SD Only & 91.2 & 69.0 [50.8, 82.7] & 98.8 [93.6, 99.8] & 87.2 & 0.969 \\*
DLN (Simplified) & 92.9 & 79.3 [61.6, 90.2] & 97.6 [91.7, 99.3] & 90.3 & 0.936 \\
\midrule
\multicolumn{6}{c}{\textbf{External Test (Fra + Alg)}} \\*
Raw CNN & 87.7 & 62.5 [47.0, 75.8] & 97.2 [92.0, 99.0] & 82.7 & 0.872 \\*
MG Only & 84.2 & 45.0 [30.7, 60.2] & 99.1 [94.8, 99.8] & 75.6 & 0.844 \\*
TAR Only & 86.3 & 52.5 [37.5, 67.1] & 99.1 [94.8, 99.8] & 79.5 & 0.872 \\*
SD Only & 84.2 & 52.5 [37.5, 67.1] & 96.2 [90.7, 98.5] & 77.2 & 0.862 \\*
DLN (Simplified) & 87.0 & 60.0 [44.6, 73.7] & 97.2 [92.0, 99.0] & 81.6 & 0.832 \\
\midrule
\multicolumn{6}{c}{\textbf{External Test (USA)}} \\*
Raw CNN & 90.5 & 66.7 [46.7, 82.0] & 100.0 [94.0, 100.0] & 86.9 & 0.958 \\*
MG Only & 79.8 & 29.2 [14.9, 49.2] & 100.0 [94.0, 100.0] & 66.4 & 0.874 \\*
TAR Only & 79.8 & 29.2 [14.9, 49.2] & 100.0 [94.0, 100.0] & 66.4 & 0.873 \\*
SD Only & 82.1 & 41.7 [24.5, 61.2] & 98.3 [91.1, 99.7] & 72.9 & 0.951 \\*
DLN (Simplified) & 88.1 & 58.3 [38.8, 75.5] & 100.0 [94.0, 100.0] & 83.0 & 0.871 \\*
\bottomrule
\caption{\sf Matched standard-label patient results. Accuracy, Sensitivity, Specificity, and macro-$\mathcal F_1$ are percentages; AUC is on the 0-1 scale. Brackets give 95\% Wilson intervals for sensitivity and specificity. For the simplified DLN, AUC is computed from window-vote fractions rather than calibrated probabilities.}\label{tab:controls-standard}\\
\end{longtable}\endgroup

\begingroup\normalsize
\renewcommand{\arraystretch}{1.1}\setlength{\tabcolsep}{5pt}
\setlength{\LTcapwidth}{\textwidth}
\begin{longtable}{lccc}
\multicolumn{4}{c}{\tablename\ \thetable. Paired model comparisons (standard labels)} \\
\toprule
\textbf{Control} & \textbf{$\Delta$ Sensitivity} & \textbf{$\Delta$ Macro-$\mathcal F_1$} & \textbf{Accuracy $p_{\mathrm{adj}}$} \\
\midrule\endfirsthead
\multicolumn{4}{c}{\tablename\ \thetable\ (continued)} \\
\toprule
\textbf{Control} & \textbf{$\Delta$ Sensitivity} & \textbf{$\Delta$ Macro-$\mathcal F_1$} & \textbf{Accuracy $p_{\mathrm{adj}}$} \\
\midrule\endhead
\endfoot\endlastfoot
\multicolumn{4}{c}{\textbf{Test}} \\*
MG Only & +10.3 [+0.0, +24.1] & +1.9 [-3.1, +7.7] & 1.000 \\*
TAR Only & +17.2 [+3.4, +31.0] & +3.7 [-2.6, +11.2] & 1.000 \\*
SD Only & +13.8 [+3.4, +27.6] & +3.3 [-2.0, +10.1] & 1.000 \\*
DLN (Simplified) & +3.4 [+0.0, +10.3] & +0.2 [-3.0, +4.0] & 1.000 \\
\midrule
\multicolumn{4}{c}{\textbf{External Test (Fra + Alg)}} \\*
MG Only & +17.5 [+7.5, +30.0] & +7.2 [+1.1, +13.8] & 1.000 \\*
TAR Only & +10.0 [+2.5, +20.0] & +3.2 [-1.4, +8.5] & 1.000 \\*
SD Only & +10.0 [+2.5, +20.0] & +5.5 [+0.8, +11.5] & 1.000 \\*
DLN (Simplified) & +2.5 [+0.0, +7.5] & +1.1 [+0.0, +4.0] & 1.000 \\
\midrule
\multicolumn{4}{c}{\textbf{External Test (USA)}} \\*
MG Only & +37.5 [+16.7, +58.3] & +20.5 [+9.7, +31.8] & 0.094 \\*
TAR Only & +37.5 [+16.7, +58.3] & +20.5 [+9.7, +31.8] & 0.094 \\*
SD Only & +25.0 [+8.3, +41.7] & +13.9 [+5.5, +24.5] & 0.297 \\*
DLN (Simplified) & +8.3 [+0.0, +20.8] & +3.9 [+0.0, +10.3] & 1.000 \\*
\bottomrule
\caption{\sf CNN-minus-control differences under standard labeling, in percentage points. Brackets give unadjusted 95\% patient-bootstrap intervals. The $p$-values test paired accuracy differences using McNemar\textquotesingle s test, with Holm adjustment across all 24 comparisons under both labeling schemes.}\label{tab:paired-standard}\\
\end{longtable}\endgroup

Across both labeling schemes, none of the 24 paired accuracy tests is significant after Holm adjustment. Table~\ref{tab:paired-standard} gives patient-bootstrap intervals for differences in sensitivity and macro-F1.

\subsection{Dual-Model Inference Framework}

Table~\ref{tab:agreement-standard} reports patient-level agreement and shared errors. CNN and DLN predictions agree for 98.2\%, 99.3\%, and 97.6\% of the internal, France + Algeria, and USA cohorts, respectively. These fractions measure how often the framework can display a DLN rationale alongside the CNN prediction.

\begin{samepage}
The dual-inference framework is summarized as:

\begin{itemize}\item \textbf{\textcolor{ForestGreen!80!black}{CNN:}} primary classifier producing predictive probabilities and the final decision output.\item \textbf{\textcolor{yellow!50!Brown}{DLN:}} provides an explicit, rule-based rationale alongside an agreeing CNN prediction.\end{itemize}
\end{samepage}

The paired output reports a continuous CNN score and whether an explicit glucose condition supports the same class. Under standard labeling, the window rule is TAR $>5.92\%$. At the patient level, a T2D rationale states that at least half of the evaluated windows satisfy this rule; a non-T2D rationale states that fewer than half satisfy it. If the patient-level predictions disagree, only the CNN output is displayed. This policy leaves the CNN decision unchanged and retains all patients in the evaluation.

\begin{table}[H]\centering\normalsize
\renewcommand{\arraystretch}{1.3}\setlength{\tabcolsep}{5pt}
\begin{tabular}{lccc}
\toprule
\textbf{Metric} & \textbf{Test} & \textbf{External Test (Fra + Alg)} & \textbf{External Test (USA)} \\
\midrule
Agree & 111 & 145 & 82 \\
Disagree & 2 & 1 & 2 \\
Agree but Wrong & 7 & 18 & 8 \\
Shared FN & 5 & 15 & 8 \\
Shared FP & 2 & 3 & 0 \\
\bottomrule\end{tabular}
\caption{\sf Patient counts for CNN/DLN agreement under standard labeling. Shared errors count jointly misclassified patients.}
\label{tab:agreement-standard}
\end{table}

All CNN FNs are shared with the simplified DLN in each of the three cohorts. Agreement, therefore, describes consistency between the outputs, including their shared mistakes.

\subsection{Medication and Recording Continuity}

Table~\ref{tab:medication-standard} separates the held-out patients by recorded medication. In France + Algeria, the CNN detects 15 of 27 T2D patients taking no medication and 10 of 12 taking diabetes medication. This no-medication group accounts for 12 of the 15 false negatives in that cohort. Internally, the corresponding sensitivities are 5/7 and 18/21. Errors also occur in patients taking no medication; subgroup intervals quantify uncertainty in these estimates.

\begin{table}[H]\centering\normalsize
\renewcommand{\arraystretch}{1.3}\setlength{\tabcolsep}{5pt}
\begin{tabular}{lcccc}
\toprule
\textbf{Medication Group} & \textbf{Patients (T2D)} & \textbf{FN} & \textbf{Sensitivity} & \textbf{Specificity} \\
\midrule
\multicolumn{5}{c}{\textbf{Test}} \\ \midrule
No Medication & 65 (7) & 2 & 71.4 [35.9, 91.8] & 96.6 [88.3, 99.0] \\
Diabetes Medication & 22 (21) & 3 & 85.7 [65.4, 95.0] & 100.0 [20.7, 100.0] \\
Other / Unresolved & 26 (1) & 0 & 100.0 [20.7, 100.0] & 96.0 [80.5, 99.3] \\
\multicolumn{5}{c}{\textbf{External Test (Fra + Alg)}} \\ \midrule
No Medication & 125 (27) & 12 & 55.6 [37.3, 72.4] & 99.0 [94.4, 99.8] \\
Diabetes Medication & 14 (12) & 2 & 83.3 [55.2, 95.3] & 50.0 [9.5, 90.5] \\
Other / Unresolved & 7 (1) & 1 & 0.0 [0.0, 79.3] & 83.3 [43.6, 97.0] \\
\bottomrule\end{tabular}
\caption{\sf CNN performance by recorded medication under standard labels. Patient counts give T2D counts in parentheses. Sensitivity and specificity are percentages with 95\% Wilson intervals; FN denotes false negatives.}
\label{tab:medication-standard}
\end{table}

\textbf{Recording continuity.} The strict 15-minute continuity restriction retains 107/113 internal-test patients and 138/146 France + Algeria patients. Internal sensitivity is 23/28 (82.1 [64.4, 92.1]\%) and specificity is 76/79 (96.2 [89.4, 98.7]\%). The corresponding external rates are 24/38 (63.2 [47.3, 76.6]\%) and 98/100 (98.0 [93.0, 99.4]\%), with 95\% Wilson intervals. Five internal and eight external recordings fail the continuity rule; one internal patient lacks a matching chronology. The external sensitivity estimate is close to the full-cohort value of 62.5\%, so restricting to regularly spaced recordings does not remove the observed sensitivity limitation. These nested subgroup results describe continuity of the exported records; they do not isolate meal or medication effects.
\subsection{ND/PD Classification}

Table~\ref{tab:ndpd-standard} reports the separate ND/PD task. For this analysis, we separately evaluate the CNN trained to distinguish ND from PD under standard labeling, with PD as the positive class, using one mean probability per patient and the fixed 0.5 threshold. T2D patients are excluded from this task. We apply the same patient-level uncertainty procedure. Temperature fitting uses only the 40 validation patients, preserving decisions at 0.5.

\begin{table}[H]\centering\normalsize
\renewcommand{\arraystretch}{1.3}\setlength{\tabcolsep}{5pt}
\begin{tabular}{lccc}
\toprule
\textbf{Metric} & \textbf{Test} & \textbf{External Test (Fra + Alg)} & \textbf{External Test (USA)} \\
\midrule
Patients (\textcolor{ForestGreen}{PD} / \textcolor{blue}{ND}) & 84 (41 / 43) & 106 (45 / 61) & 60 (51 / 9) \\
TP / FN & 38 / 3 & 38 / 7 & 33 / 18 \\
TN / FP & 8 / 35 & 23 / 38 & 7 / 2 \\
Accuracy (\%) & 54.8 [44.1, 65.0] & 57.5 [48.0, 66.5] & 66.7 [54.1, 77.3] \\
Sensitivity (\%) & 92.7 [80.6, 97.5] & 84.4 [71.2, 92.3] & 64.7 [51.0, 76.4] \\
Specificity (\%) & 18.6 [9.7, 32.6] & 37.7 [26.6, 50.3] & 77.8 [45.3, 93.7] \\
AUC & 0.626 [0.502, 0.744] & 0.737 [0.634, 0.831] & 0.773 [0.619, 0.908] \\
Raw ECE (\%) & 23.7 & 20.5 & 27.2 \\
Calibrated ECE (\%) & 19.0 & 17.2 & 30.2 \\
\bottomrule\end{tabular}
\caption{\sf Patient-level ND/PD results under standard labeling. PD is the positive class. Brackets show 95\% Wilson intervals for accuracy, sensitivity, and specificity, and patient-bootstrap intervals for AUC. Calibration is applied to each patient's mean probability across non-overlapping evaluation windows.}
\label{tab:ndpd-standard}
\end{table}
High PD sensitivity internally and in France + Algeria is accompanied by low specificity. USA performance has substantial uncertainty, with only nine ND patients.

\subsection{Training Variability}

We assess standard-label training variability using the primary seed 42 and two further seeds, 43 and 44, with the same architecture, patient partitions, optimizer, and decision threshold. These runs select the checkpoint with the lowest validation loss and form a separate sensitivity analysis using non-overlapping evaluation windows. Differences from the primary model reflect checkpoint selection as well as the seed.

Across these fits, internal-test accuracy ranges from 90.3-92.9\%, France + Algeria accuracy from 87.0-89.0\%, and USA accuracy from 89.3-91.7\%. External sensitivity ranges from 62.5-67.5\% and 62.5-70.8\%, respectively. These ranges describe variation across three fits, not patient confidence intervals. We report all seeds without selecting a best run or forming an ensemble.

\subsection{Training Window Overlap}

We also train the standard-label CNN on non-overlapping windows, selecting every 96th window from each patient's stored sequence. This retains all 383 training patients and reduces the training set from 212,376 to 2,336 windows. We use the same seeds (42, 43, and 44), architecture, optimizer settings, and validation-based checkpoint selection as the additional overlapping-window fits. Training and checkpoint selection use the same validation procedure for both conditions. Final evaluation averages the same non-overlapping windows for each patient under both training conditions.

\begin{table}[H]\centering\normalsize
\renewcommand{\arraystretch}{1.3}\setlength{\tabcolsep}{5pt}
\begin{tabular}{lcccc}
\toprule
\textbf{Cohort} & \textbf{Training Windows} & \textbf{Accuracy} & \textbf{Sensitivity} & \textbf{Specificity} \\
\midrule
Test & Overlapping & 90.3-92.9 & 79.3-86.2 & 91.7-97.6 \\
Test & Non-overlapping & 88.5-92.0 & 86.2-86.2 & 89.3-94.0 \\
External Test (Fra + Alg) & Overlapping & 87.0-89.0 & 62.5-67.5 & 96.2-97.2 \\
External Test (Fra + Alg) & Non-overlapping & 88.4-88.4 & 60.0-65.0 & 97.2-99.1 \\
External Test (USA) & Overlapping & 89.3-91.7 & 62.5-70.8 & 100.0-100.0 \\
External Test (USA) & Non-overlapping & 89.3-91.7 & 62.5-70.8 & 100.0-100.0 \\
\bottomrule\end{tabular}
\caption{\sf Effect of training-window overlap under standard labeling. Values are percentage ranges across seeds 42, 43, and 44, not patient confidence intervals. Both conditions use the same held-out patients and select checkpoints by validation loss.}
\label{tab:training-stride}
\end{table}

In Table~\ref{tab:training-stride}, accuracy ranges overlap under the two training strategies in all three cohorts and are identical in the USA. Thinning also changes the training budget: the number of optimizer steps per epoch and the class weight depend on the retained windows. Both conditions use windows defined by stored reading positions.

\subsection{Input Window Length}

We evaluate input lengths from 1 to 24 nominal hours in one-hour increments under standard labeling, with four readings per hour. For input width $w$ in nominal hours, each model receives the first $4w$ readings of the original 96-reading window. All lengths use matching patient partitions, labels, window starts, and counts. Training uses overlapping windows; evaluation starts remain 96 readings apart, with probabilities averaged per patient. Thus, no evaluation windows overlap at any input length.

\begin{figure}[H]\centering
\includegraphics[width=422.33774pt,height=142.68727pt]{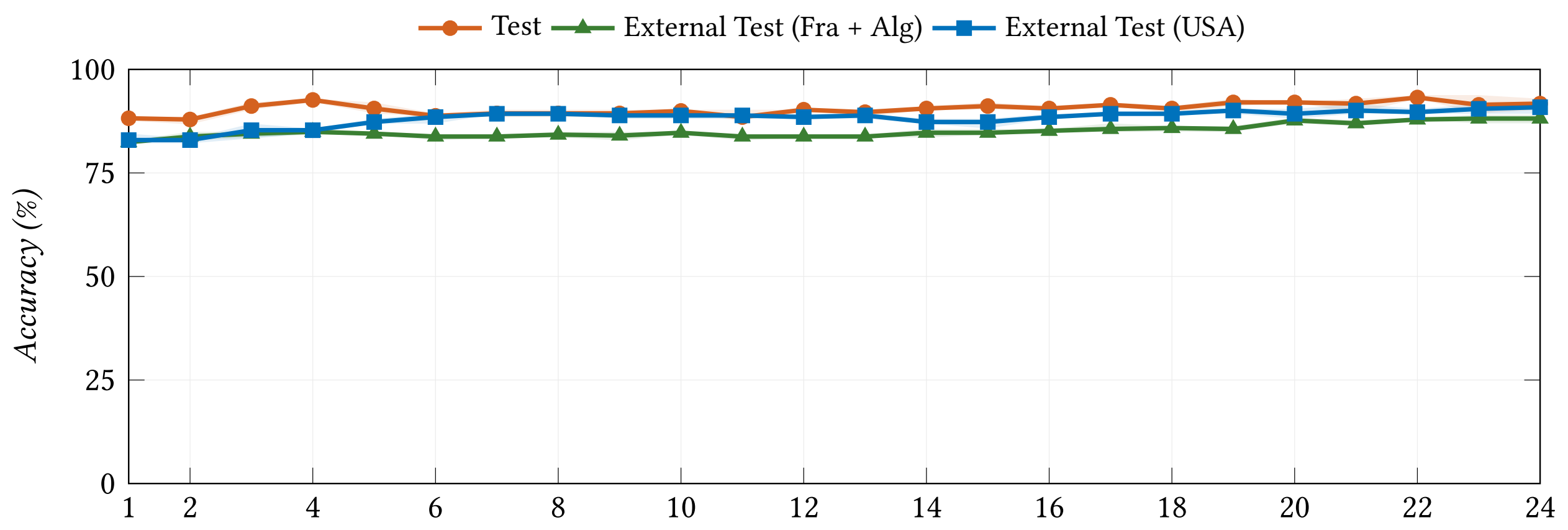}\par
\includegraphics[width=422.33774pt,height=130.15326pt]{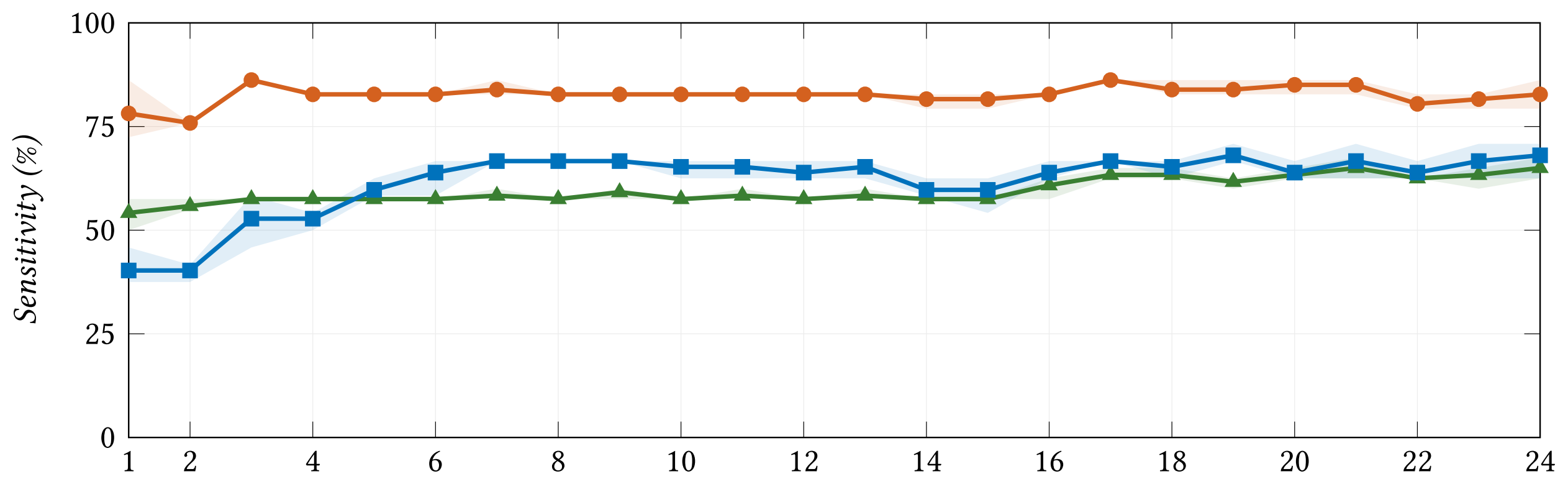}\par
\includegraphics[width=422.37375pt,height=145.14168pt]{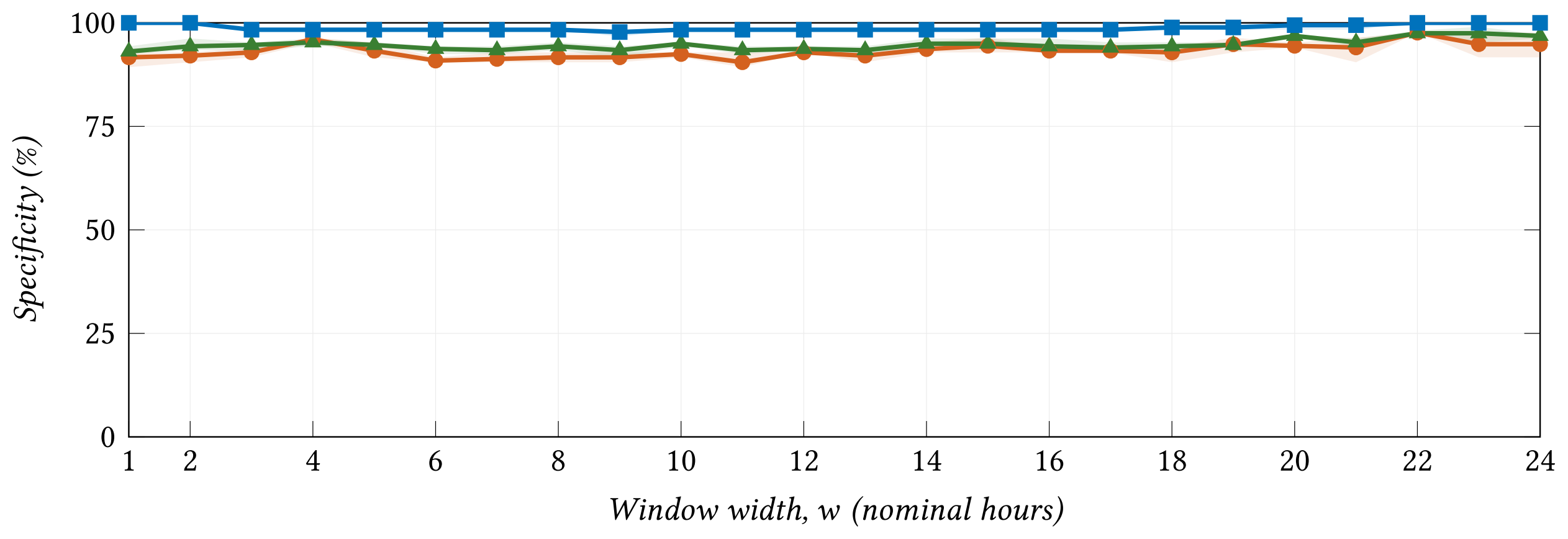}\par
\caption{\sf Patient-level classification under standard labeling across input lengths. Lines show means and shading shows the minimum-maximum across seeds 42, 43, and 44. Bands describe training variability, not patient confidence intervals. All lengths use matched, non-overlapping evaluation starts and mean probabilities per patient. Nominal window length does not represent total recording time per patient.}
\Description[Three panels show accuracy, sensitivity, and specificity against input length from one to 24 hours for the internal, France and Algeria, and USA test cohorts. Lines give means and shaded bands give ranges across three training seeds. External sensitivity generally increases with longer inputs; specificity remains high.]{Three panels show accuracy, sensitivity, and specificity against input length from one to 24 hours for the internal, France and Algeria, and USA test cohorts. Lines give means and shaded bands give ranges across three training seeds. External sensitivity generally increases with longer inputs; specificity remains high.}
\label{fig:duration-sweep}
\end{figure}

We train a model for each length with seeds 42, 43, and 44, holding the convolutional settings, hidden widths, optimizer, and validation-based checkpoint selection fixed. The shorter flattened input changes the parameter count from 1,513 at one hour to 13,289 at 24 hours. Fig.~\ref{fig:duration-sweep} shows mean accuracy, sensitivity, and specificity across the three seeds, together with their ranges.

Models trained with longer inputs show higher external T2D sensitivity in these runs. From one to 24 hours, mean sensitivity increases from 54.2\% to 65.0\% in France + Algeria and from 40.3\% to 68.1\% in the USA, whereas specificity remains high. Mean accuracy increases from 82.4\% to 88.1\% and from 82.9\% to 90.9\%, respectively. Short inputs retain high specificity but miss more T2D cases. As non-T2D patients form the majority, accuracy understates this loss of sensitivity.

The duration response also differs between populations. In the USA, most of the sensitivity gain occurs within the first 6-8 hours, followed by smaller fluctuations. In France + Algeria, sensitivity changes little across much of the shorter-input range and rises more consistently from approximately 16 hours onward. These patterns are consistent with broader glucose coverage helping distinguish T2D, with the useful coverage varying between cohorts. They support retaining the 24-hour input as a common reference, without identifying a universally sufficient shorter window or establishing 24 hours as an optimum.

The experiment varies both within-window coverage and model size, so their contributions cannot be separated. Patient predictions still combine windows from multi-day recordings; a shorter input does not imply that the same performance can be obtained from that total wear time. Shaded ranges show variability across three seeds, with patient-level Wilson intervals calculated separately for each fit.

\subsection{Single-Window and Multi-Window Classification}\label{sec:single-window}

We compare the first stored 96-reading window from each patient with the primary multi-window aggregation, using the same fitted models and patient labels. Table~\ref{tab:single-window-standard} reports both outputs. From one window per patient, CNN accuracy is 91.2\% internally, 87.0\% in France + Algeria, and 86.9\% in the USA. Multi-window aggregation gives 92.9\%, 87.7\%, and 90.5\%, respectively. Single-window sensitivity is 79.3\%, 62.5\%, and 58.3\%, compared with 82.8\%, 62.5\%, and 66.7\% when multiple windows are combined.

The CNN's multi-minus-single accuracy differences are 1.8 percentage points internally (95\% paired bootstrap interval $-2.7$ to $6.2$), 0.7 points in France + Algeria ($-3.4$ to $4.8$), and 3.6 points in the USA ($-1.2$ to $9.5$). None of the 12 CNN/DLN accuracy comparisons across both label schemes is significant after Holm adjustment. These intervals do not establish equivalence.

The first stored 96-reading block per patient achieves the single-window performance reported here. Multi-window aggregation has modestly higher CNN accuracy point estimates and cohort-dependent sensitivity differences; in the USA, it detects two additional T2D patients overall (16/24 versus 14/24). The comparison characterizes inference from one block and from multiple blocks in the same patients. Gaps in some recordings prevent treating every block as an uninterrupted day, and these results do not establish the optimal wear duration.

\begin{table}[H]\centering\normalsize
\renewcommand{\arraystretch}{1.3}\setlength{\tabcolsep}{5pt}
\begin{tabular}{lcccc}
\toprule
\textbf{Model} & \textbf{Windows} & \textbf{Accuracy} & \textbf{Sensitivity} & \textbf{Specificity} \\
\midrule
\multicolumn{5}{c}{\textbf{Test}} \\ \midrule
CNN & Single & 91.2 [84.5, 95.1] & 79.3 [61.6, 90.2] & 95.2 [88.4, 98.1] \\
CNN & Multi & 92.9 [86.6, 96.4] & 82.8 [65.5, 92.4] & 96.4 [90.0, 98.8] \\
DLN & Single & 92.9 [86.6, 96.4] & 79.3 [61.6, 90.2] & 97.6 [91.7, 99.3] \\
DLN & Multi & 92.9 [86.6, 96.4] & 79.3 [61.6, 90.2] & 97.6 [91.7, 99.3] \\
\multicolumn{5}{c}{\textbf{External Test (Fra + Alg)}} \\ \midrule
CNN & Single & 87.0 [80.6, 91.5] & 62.5 [47.0, 75.8] & 96.2 [90.7, 98.5] \\
CNN & Multi & 87.7 [81.4, 92.1] & 62.5 [47.0, 75.8] & 97.2 [92.0, 99.0] \\
DLN & Single & 87.0 [80.6, 91.5] & 57.5 [42.2, 71.5] & 98.1 [93.4, 99.5] \\
DLN & Multi & 87.0 [80.6, 91.5] & 60.0 [44.6, 73.7] & 97.2 [92.0, 99.0] \\
\multicolumn{5}{c}{\textbf{External Test (USA)}} \\ \midrule
CNN & Single & 86.9 [78.1, 92.5] & 58.3 [38.8, 75.5] & 98.3 [91.1, 99.7] \\
CNN & Multi & 90.5 [82.3, 95.1] & 66.7 [46.7, 82.0] & 100.0 [94.0, 100.0] \\
DLN & Single & 84.5 [75.3, 90.7] & 45.8 [27.9, 64.9] & 100.0 [94.0, 100.0] \\
DLN & Multi & 88.1 [79.5, 93.4] & 58.3 [38.8, 75.5] & 100.0 [94.0, 100.0] \\
\bottomrule\end{tabular}
\caption{\sf Single-window and multi-window patient classification under standard labels. Values are percentages with 95\% Wilson intervals. Single uses the first stored 96-reading window; Multi aggregates disjoint windows. Both use the same patients and fitted models. DLN denotes the simplified trained rule.}
\label{tab:single-window-standard}
\end{table}

\begin{figure}[H]\vspace{6pt}\centering
\begin{tabular}{@{\hspace{2pt}}c@{\hspace{8pt}}c@{\hspace{12pt}{\color{black!15}\vrule width 0.4pt}\hspace{12pt}}c@{\hspace{2pt}}}
 & \small\textbf{Predicted non-T2D} & \small\textbf{Predicted T2D} \\[5pt]
\rotatebox{90}{\small\textbf{Actual non-T2D}} &
\begin{subfigure}[c]{0.44\textwidth}\centering
\includegraphics[width=196.22537pt,height=106.09471pt]{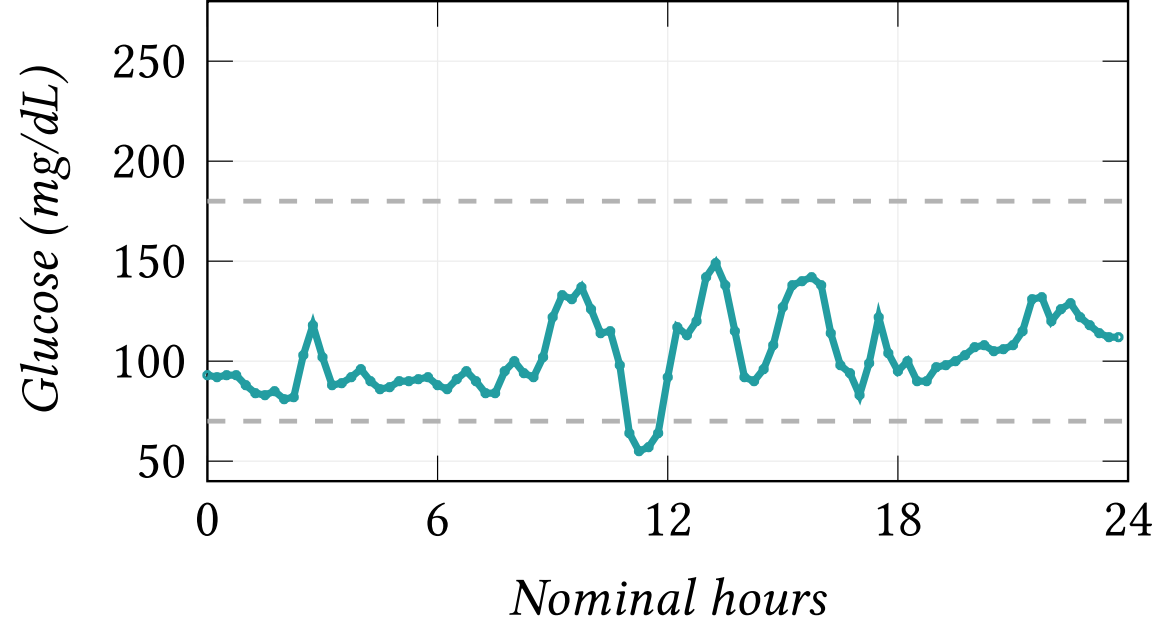}
\caption{True Negative (TN)\\ $p_{\mathrm{single}}=7.2\%$, $p_{\mathrm{multi}}=0.4\%$.}
\end{subfigure} &
\begin{subfigure}[c]{0.44\textwidth}\centering
\includegraphics[width=196.22537pt,height=106.09471pt]{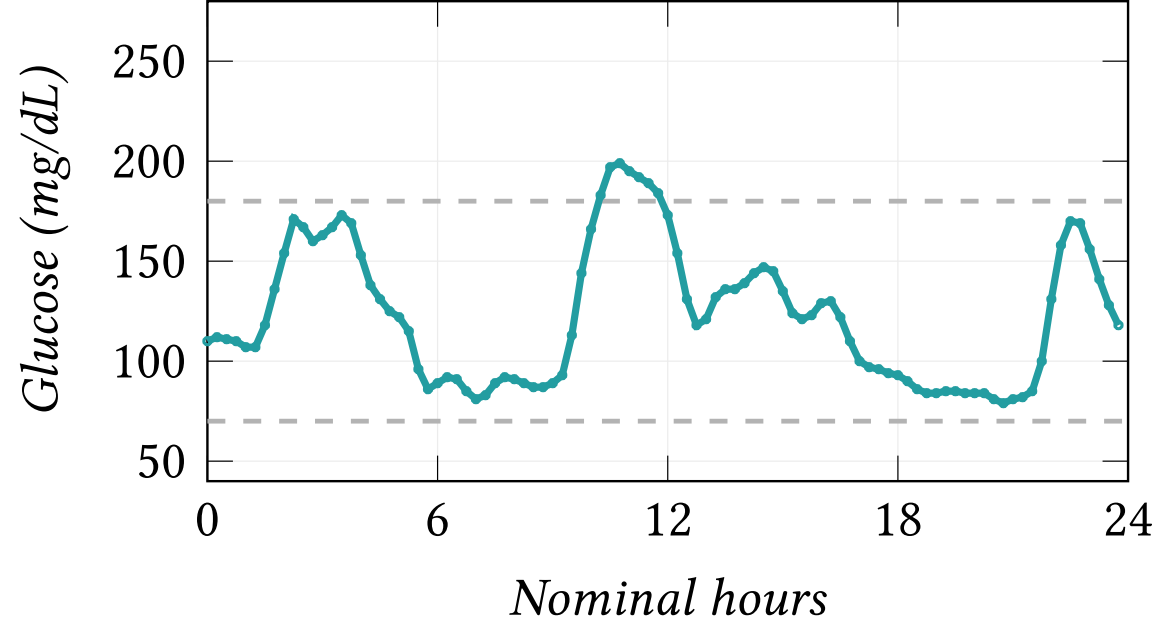}
\caption{False Positive (FP)\\ $p_{\mathrm{single}}=72.8\%$, $p_{\mathrm{multi}}=62.9\%$.}
\end{subfigure} \\ \rule[-4pt]{0pt}{14pt} & & \\ \noalign{{\color{black!15}\hrule height 0.4pt}}\rule[-4pt]{0pt}{14pt} & & \\
\rotatebox{90}{\small\textbf{Actual T2D}} &
\begin{subfigure}[c]{0.44\textwidth}\centering
\includegraphics[width=196.22537pt,height=106.09471pt]{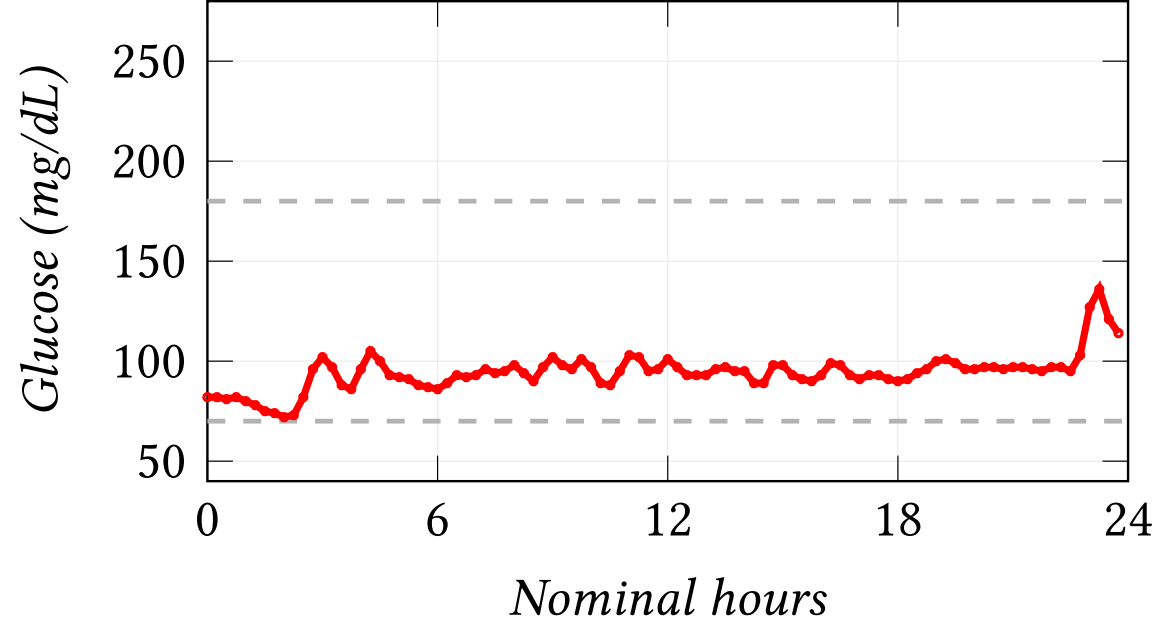}
\caption{False Negative (FN)\\ $p_{\mathrm{single}}=22.1\%$, $p_{\mathrm{multi}}=1.9\%$.}
\end{subfigure} &
\begin{subfigure}[c]{0.44\textwidth}\centering
\includegraphics[width=196.22537pt,height=106.09471pt]{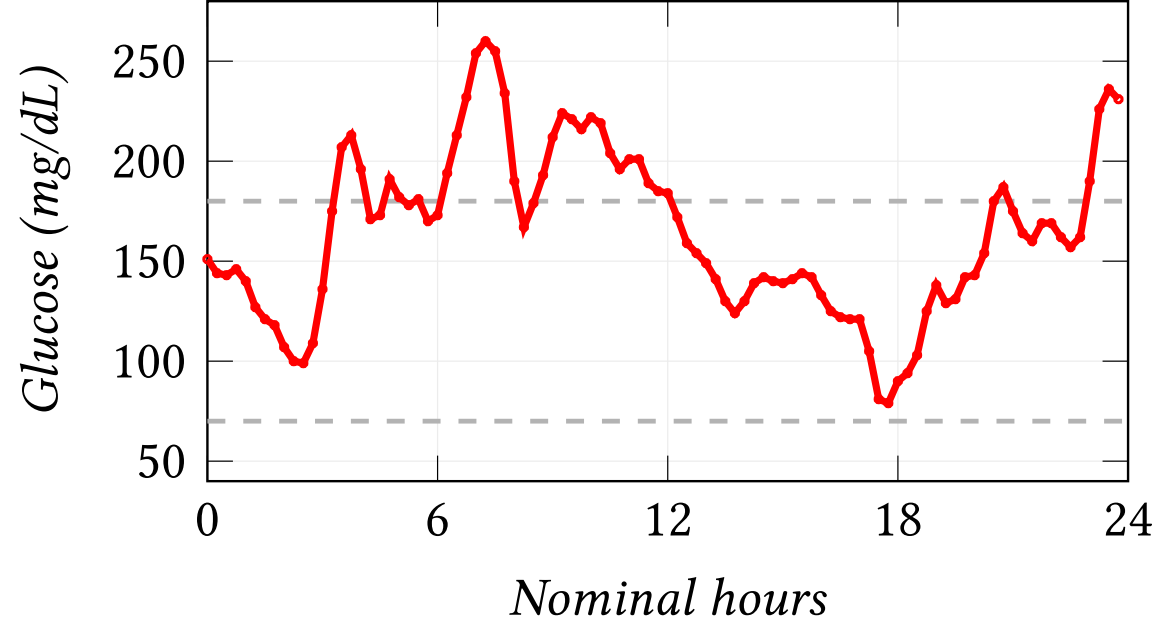}
\caption{True Positive (TP)\\ $p_{\mathrm{single}}=84.1\%$, $p_{\mathrm{multi}}=97.0\%$.}
\end{subfigure} \\[7pt]
\end{tabular}
\caption[First-window examples under standard labeling]{\sf First-window examples under standard labels from External Test (Fra + Alg), arranged by actual class (rows) and single-window CNN prediction (columns). Red traces denote T2D; teal traces denote non-T2D. Within each category, the patient with the smallest hashed identifier is selected among those whose single-window CNN and DLN decisions agree, independently of confidence or trace appearance. Panels report calibrated single- and multi-window T2D probabilities. Dashed lines mark 70 and 180 mg/dL; time assumes 15-minute sampling.}
\Description[Four agreeing CNN/DLN examples arranged as a confusion matrix: true negative and false positive in the top non-T2D row, false negative and true positive in the bottom T2D row. Columns indicate single-window predictions. T2D traces are red and non-T2D traces teal. The CNN classifications persist under multi-window aggregation, including both illustrated errors.]{Four agreeing CNN/DLN examples arranged as a confusion matrix: true negative and false positive in the top non-T2D row, false negative and true positive in the bottom T2D row. Columns indicate single-window predictions. T2D traces are red and non-T2D traces teal. The CNN classifications persist under multi-window aggregation, including both illustrated errors.}
\label{fig:single-window-examples}\end{figure}

\textbf{Illustrative predictions.} Fig.~\ref{fig:single-window-examples} shows one example per confusion category from France + Algeria, selected among agreeing single-window CNN and DLN decisions. For the T2D patient in panel (c), the first window has no readings above 180 mg/dL. Both models incorrectly predict non-T2D, and the multi-window CNN probability remains below 0.5. For the non-T2D patient in panel (b), TAR is 7.3\%, exceeding the DLN threshold of 5.92\%. The CNN also predicts T2D: its probability is 72.8\% from one window and 62.9\% after aggregation, both above the 50\% decision threshold. In panel (d), TAR is 34.4\% and both models correctly predict T2D; the CNN probability increases from 84.1\% to 97.0\% after aggregation. The true negative also remains correctly classified. The examples illustrate how a glucose-based rationale accompanies an agreeing prediction, including a shared error. Selecting these cases for agreement does not establish that the models use the same reasoning.

\subsection{Reduced Labeling}\label{sec:reduced}

Table~\ref{tab:results-reduced} reports reduced-label internal test accuracy of 92.9\%. External accuracies are 94.5\% in France + Algeria and 96.4\% in the USA. Sensitivities are 80.0\% (24/30) and 84.2\% (16/19), with six and three missed T2D patients. The reduced scheme has fewer positive patients; these results refer to the FPG/A1c-defined classification task.

The trained reduced-label DLN simplifies to \textbf{\textcolor{Maroon}{TAR}} $>7.95\%$ or \textbf{\textcolor{Maroon}{SD}} $>30.78$ mg/dL. This expression uses two of the seven training features, combining elevated-glucose exposure with glucose variability.

\begin{table}[H]\centering\normalsize
\renewcommand{\arraystretch}{1.3}\setlength{\tabcolsep}{5pt}
\begin{tabular}{lccc}
\toprule
\textbf{Metric} & \textbf{Test} & \textbf{External Test (Fra + Alg)} & \textbf{External Test (USA)} \\
\midrule
Patients & 113 & 146 & 84 \\
TP / FN & 23 / 4 & 24 / 6 & 16 / 3 \\
TN / FP & 82 / 4 & 114 / 2 & 65 / 0 \\
Accuracy (\%) & 92.9 [86.6, 96.4] & 94.5 [89.6, 97.2] & 96.4 [90.0, 98.8] \\
Sensitivity (\%) & 85.2 [67.5, 94.1] & 80.0 [62.7, 90.5] & 84.2 [62.4, 94.5] \\
Specificity (\%) & 95.3 [88.6, 98.2] & 98.3 [93.9, 99.5] & 100.0 [94.4, 100.0] \\
Macro-$\mathcal F_1$ (\%) & 90.3 [83.4, 96.3] & 91.2 [84.1, 96.7] & 94.6 [86.2, 100.0] \\
AUC & 0.968 [0.916, 0.997] & 0.885 [0.773, 0.972] & 0.981 [0.943, 1.000] \\
PPV (\%) & 85.2 [67.5, 94.1] & 92.3 [75.9, 97.9] & 100.0 [80.6, 100.0] \\
NPV (\%) & 95.3 [88.6, 98.2] & 95.0 [89.5, 97.7] & 95.6 [87.8, 98.5] \\
\bottomrule\end{tabular}
\caption{\sf Patient-level CNN results under reduced labeling. Brackets give 95\% Wilson intervals for rates and patient-bootstrap intervals for macro-$\mathcal F_1$ and AUC. PPV and NPV refer to the observed cohort prevalence. Each patient has equal weight.}
\label{tab:results-reduced}
\end{table}

\begin{figure}[H]\centering
\includegraphics[width=209.22273pt,height=190.75374pt]{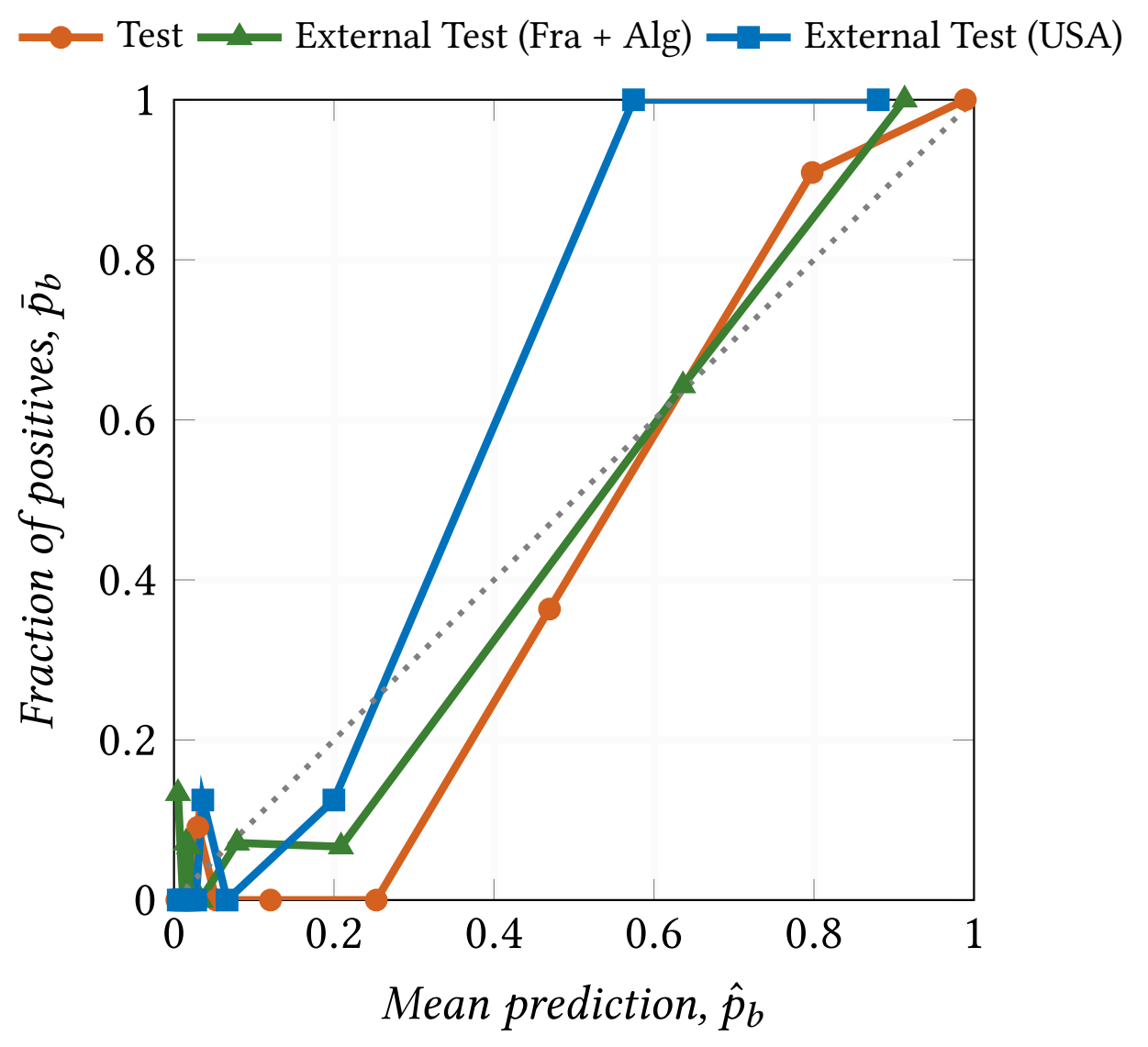}
\caption{\sf Calibration curves under reduced labeling for \textcolor{BurntOrange!50!BrickRed}{Test}, \textcolor{OliveGreen}{External Test (France + Algeria)}, and \textcolor{RoyalBlue}{External Test (USA)}. Points closer to the dotted diagonal indicate better bin-wise calibration. Lines connect the ten ECE bin summaries.}
\label{fig:calibration-reduced}
\Description[Observed T2D fraction versus mean calibrated patient probability for three evaluation cohorts. The diagonal represents perfect calibration.]{Observed T2D fraction versus mean calibrated patient probability for three evaluation cohorts. The diagonal represents perfect calibration.}\end{figure}

These results characterize the correspondence between free-living glucose patterns and the FPG/A1c reference. Together with the standard-label analysis, they show why the laboratory definition is part of the classification task: the same external participants yield different positive groups and operating characteristics. Fig.~\ref{fig:calibration-reduced} shows patient-level calibration for this target. Appendix~\ref{app:reduced-results} reports raw and calibrated ECE, matched controls, CNN-DLN agreement, ND/PD results, and training variability.

\section{Discussion}

Free-living CGM provides repeated glucose measurements during daily activities. Our results examine how these recordings can support patient classification through raw sequences, individual glucose summaries, and learned symbolic rules. Evaluating the fitted predictors on the same patients makes their operating characteristics directly comparable. Under standard labeling, the CNN and simplified DLN have the same internal-test accuracy, whereas the CNN has higher external sensitivity at the specified thresholds. The metric controls also provide competitive discrimination. In the USA, the CNN identifies 16 of 24 T2D patients, compared with 14 for the DLN and seven for the MG- and TAR-only controls; all four correctly classify the 60 non-T2D patients. In France + Algeria, CNN and TAR-only AUC are both 0.872 despite different sensitivities at their specified thresholds. Table~\ref{tab:paired-standard} reports uncertainty in the paired comparisons. These findings make the choice of representation relevant to both the desired output and the sensitivity-specificity tradeoff.

The dual-model framework pairs a probability with an explicit glucose-based condition when the branches agree. Reporting agreement together with shared errors shows when this combined output is available and how often both branches miss the same patients. Alongside the capabilities summarized in Table~\ref{tab:method-context}, our study connects probabilistic and symbolic outputs with matched patient-level comparisons and independent external evaluation.

The overlap and input-length analyses answer different modeling questions. Reducing training from 212,376 overlapping windows to 2,336 non-overlapping windows produces overlapping external accuracy ranges across the three seeds. This provides no consistent external accuracy advantage for dense temporal oversampling in these runs, although thinning also changes the optimization budget. In contrast, shorter inputs primarily reduce external T2D sensitivity whereas specificity remains high.  The reduced-label analysis separately shows how the diagnostic reference changes the positive group and the classification target.

The single-window comparison shows that classification information is already present in the first stored 96-reading block: standard-label CNN accuracy ranges from 86.9\% to 91.2\% across the three cohorts. Multi-window aggregation changes some patient decisions and yields higher point estimates of CNN accuracy, although the paired intervals do not establish an accuracy improvement. In the agreeing examples, both the false positive and false negative persist after aggregation. These cases illustrate why agreement and additional windows do not guarantee a correct patient classification.

These findings guide the design and evaluation of CGM classifiers. Individual glucose summaries provide useful reference models; a sequence model should be evaluated for the output and operating characteristics it adds on matched patients. Window counts should be distinguished from independent patient counts, and input-length comparisons should report sensitivity as well as accuracy. Our dual-model framework complements this evaluation by pairing a probability with a compact rule, whereas agreement and shared errors show how that combined output behaves across populations.

Medication subgroups also provide context for external performance. Under standard labeling, 71/96 T2D training participants (74.0\%) have recorded diabetes medication, compared with 12/40 (30.0\%) in the France + Algeria external cohort. External sensitivity is 55.6\% among patients taking no medication and 83.3\% among those with diabetes medication (Table~\ref{tab:medication-standard}). This pattern is consistent with a potential population shift: the predominantly medicated T2D training group may represent different glucose patterns from the external no-medication group. This is a hypothesis, since the observational comparison cannot separate treatment from disease severity or other participant differences. These findings support reporting medication composition with external results.

\section{Limitations and Scope}

We focus on T2D classification, with ND and PD grouped together. Distinguishing ND from PD remains more challenging. Larger external cohorts would improve precision and support demographic comparisons. Ethnicity is not recorded, and USA age and sex data are unavailable.

The window-length experiment tests shorter inputs from multi-day recordings, not shorter sensor wear. The single-window analysis uses the first 96 stored readings. Most verified first windows have regular 15-minute spacing; a few contain 30-minute gaps, and timestamps are unavailable for some patients.

Medication subgroup differences may also reflect disease severity and other patient characteristics. The records do not specify medication timing during CGM wear. Taking no medication does not establish that a participant has never received treatment or a diabetes diagnosis. Records of meals, fasting periods, activity, sleep, and illness would help separate their effects on glucose patterns.

An agreeing DLN rule provides a separate rationale, although both models may make the same error. Clinical studies can assess how the paired outputs affect follow-up decisions and patient outcomes, together with cost, convenience, and sensor adherence. A negative prediction alone cannot rule out T2D.

\section{Conclusion}\label{conclusion}

We present a dual-model framework for T2D classification from free-living CGM recordings, combining a compact CNN with interpretable DLN rules. The CNN supplies patient probabilities, whereas the DLN provides explicit glucose-based conditions that can accompany agreeing predictions. The study brings these representations together with patient-level evaluation across development and independent external cohorts.

The CNN achieves standard-label accuracies of 92.9\%, 87.7\%, and 90.5\% on the internal, France + Algeria, and USA test sets. External sensitivities of 62.5\% and 66.7\% accompany specificities of 97.2\% and 100\%. A compact TAR rule retains substantial classification performance across these cohorts, and matched controls reveal differences in sensitivity, specificity, and ranking. Dense training overlap shows no consistent external accuracy advantage in the three-seed experiments; models trained with longer inputs generally identify more T2D patients in the external cohorts. The separate label analysis shows how the diagnostic reference changes the target. Together, these findings guide the evaluation of compact CGM classifiers and the interpretation of paired probabilistic and symbolic outputs. Future studies can examine how users interpret and apply these outputs.

\begin{acks}
This work is supported in part by NeuTigers, Inc., and in part by NSF under Grant No. CCF-2416541.
\end{acks}

\section*{Ethics, Privacy, and Reproducibility}

French enrollment is covered by approval from the Comité de Protection des Personnes Île-de-France III (protocol 2023-A00353-42, April 2023). The USA cohort is covered by Advarra IRB approval (protocol Pro00085983, July 2025). Oversight of data collection in Algeria is provided by CIC, the local clinical partner.

All participants provide electronic informed consent. Data are stored on encrypted servers, with study-specific IDs replacing direct identifiers.

Computational records include saved patient partitions, source hashes, model checkpoints, prediction exports, aggregation rules, calibration parameters, and run configurations. The three-seed training analysis uses Python 3.11.9, PyTorch 2.4.0, NumPy 2.4.4, pandas 2.3.3, scikit-learn 1.8.0, and SciPy 1.17.1. Access to the study data and source code requires authorization; neither is publicly available.

\section*{AI-Assistance Disclosure}
We authored and maintained the experimental codebase, using Codex to find and debug implementation errors. We manually verified and tested the fixes we used, and we take responsibility for the accuracy of the results. ChatGPT and Codex assisted with layout and language editing, but all interpretations are our own.

\bibliographystyle{ACM-Reference-Format}
\begingroup
\interlinepenalty=10000
\bibliography{refs}
\endgroup

\appendix
\section{Additional Reduced-Label Results}\label{app:reduced-results}

Under reduced labeling (Section~\ref{sec:reduced-methods}), we report calibration, matched controls, agreement, medication subgroups, ND/PD classification, and training variability. Table~\ref{tab:cohorts-reduced} gives cohort counts; Table~\ref{tab:results-reduced} gives primary CNN results.

\begin{table}[H]\centering\normalsize
\renewcommand{\arraystretch}{1.3}\setlength{\tabcolsep}{5pt}
\begin{tabular}{lccc}
\toprule
\textbf{Partition / Cohort} & \textbf{Patients} & \textbf{\textcolor{red}{T2D}} & \textbf{\textcolor{TealBlue!80!black}{Non-T2D}} \\
\midrule
Train & 382 & 88 & 294 \\
Validation & 54 & 12 & 42 \\
Test & 113 & 27 & 86 \\
External Test (Fra + Alg) & 146 & 30 & 116 \\
External Test (USA) & 84 & 19 & 65 \\
\bottomrule\end{tabular}
\caption{\sf Patient counts under reduced labeling. Non-T2D combines ND and PD. Independent external test cohorts are collected in France + Algeria and the USA.}
\label{tab:cohorts-reduced}
\end{table}

\subsection{Calibration under Reduced Labeling}

The reduced-label patient temperature is 1.2362. With this temperature, calibrated ECE is higher than raw ECE in all three cohorts (Table~\ref{tab:calibration-reduced}). Comparing both versions makes the effect of the fixed validation transform explicit.

\begin{table}[H]\centering\normalsize
\renewcommand{\arraystretch}{1.3}\setlength{\tabcolsep}{5pt}
\begin{tabular}{lccc}
\toprule
\textbf{Metric} & \textbf{Test} & \textbf{External Test (Fra + Alg)} & \textbf{External Test (USA)} \\
\midrule
Raw ECE (\%) & 5.7 & 4.9 & 6.9 \\
Calibrated ECE (\%) & 7.4 & 5.5 & 8.4 \\
\bottomrule\end{tabular}
\caption{\sf Patient-level calibration under reduced labeling. ECE measures probability calibration. Lower values are better.}
\label{tab:calibration-reduced}
\end{table}

Fig.~\ref{fig:calibration-reduced} shows the calibrated patient probabilities.

\subsection{CNN Model Comparisons}

Table~\ref{tab:controls-reduced} compares reduced-label models. SD-only internal-test accuracy is 95.6\%, compared with 92.9\% for the CNN. The CNN has higher external sensitivity at the fixed thresholds but no consistent advantage across metrics.

\begingroup\normalsize
\renewcommand{\arraystretch}{1.1}\setlength{\tabcolsep}{5pt}
\setlength{\LTcapwidth}{\textwidth}
\begin{longtable}{lccccc}
\multicolumn{6}{c}{\tablename\ \thetable. Patient-level model comparisons (reduced labels)} \\
\toprule
\textbf{Model} & \textbf{Accuracy} & \textbf{Sensitivity} & \textbf{Specificity} & \textbf{Macro-$\mathcal F_1$} & \textbf{AUC} \\
\midrule\endfirsthead
\multicolumn{6}{c}{\tablename\ \thetable\ (continued)} \\
\toprule
\textbf{Model} & \textbf{Accuracy} & \textbf{Sensitivity} & \textbf{Specificity} & \textbf{Macro-$\mathcal F_1$} & \textbf{AUC} \\
\midrule\endhead
\endfoot\endlastfoot
\multicolumn{6}{c}{\textbf{Test}} \\*
Raw CNN & 92.9 & 85.2 [67.5, 94.1] & 95.3 [88.6, 98.2] & 90.3 & 0.968 \\*
MG Only & 93.8 & 77.8 [59.2, 89.4] & 98.8 [93.7, 99.8] & 90.9 & 0.957 \\*
TAR Only & 93.8 & 74.1 [55.3, 86.8] & 100.0 [95.7, 100.0] & 90.6 & 0.980 \\*
SD Only & 95.6 & 85.2 [67.5, 94.1] & 98.8 [93.7, 99.8] & 93.7 & 0.967 \\*
DLN (Simplified) & 93.8 & 88.9 [71.9, 96.1] & 95.3 [88.6, 98.2] & 91.6 & 0.972 \\
\midrule
\multicolumn{6}{c}{\textbf{External Test (Fra + Alg)}} \\*
Raw CNN & 94.5 & 80.0 [62.7, 90.5] & 98.3 [93.9, 99.5] & 91.2 & 0.885 \\*
MG Only & 89.7 & 53.3 [36.1, 69.8] & 99.1 [95.3, 99.8] & 81.0 & 0.889 \\*
TAR Only & 91.8 & 63.3 [45.5, 78.1] & 99.1 [95.3, 99.8] & 85.5 & 0.888 \\*
SD Only & 90.4 & 63.3 [45.5, 78.1] & 97.4 [92.7, 99.1] & 83.6 & 0.883 \\*
DLN (Simplified) & 91.1 & 76.7 [59.1, 88.2] & 94.8 [89.2, 97.6] & 86.2 & 0.914 \\
\midrule
\multicolumn{6}{c}{\textbf{External Test (USA)}} \\*
Raw CNN & 96.4 & 84.2 [62.4, 94.5] & 100.0 [94.4, 100.0] & 94.6 & 0.981 \\*
MG Only & 85.7 & 36.8 [19.1, 59.0] & 100.0 [94.4, 100.0] & 72.7 & 0.969 \\*
TAR Only & 85.7 & 36.8 [19.1, 59.0] & 100.0 [94.4, 100.0] & 72.7 & 0.934 \\*
SD Only & 85.7 & 42.1 [23.1, 63.7] & 98.5 [91.8, 99.7] & 74.3 & 0.947 \\*
DLN (Simplified) & 92.9 & 73.7 [51.2, 88.2] & 98.5 [91.8, 99.7] & 88.9 & 0.935 \\*
\bottomrule
\caption{\sf Matched reduced-label patient results. Accuracy, Sensitivity, Specificity, and macro-$\mathcal F_1$ are percentages; AUC is on the 0-1 scale. Brackets give 95\% Wilson intervals for sensitivity and specificity. For the simplified DLN, AUC is computed from window-vote fractions rather than calibrated probabilities.}\label{tab:controls-reduced}\\
\end{longtable}\endgroup

\begingroup\normalsize
\renewcommand{\arraystretch}{1.1}\setlength{\tabcolsep}{5pt}
\setlength{\LTcapwidth}{\textwidth}
\begin{longtable}{lccc}
\multicolumn{4}{c}{\tablename\ \thetable. Paired model comparisons (reduced labels)} \\
\toprule
\textbf{Control} & \textbf{$\Delta$ Sensitivity} & \textbf{$\Delta$ Macro-$\mathcal F_1$} & \textbf{Accuracy $p_{\mathrm{adj}}$} \\
\midrule\endfirsthead
\multicolumn{4}{c}{\tablename\ \thetable\ (continued)} \\
\toprule
\textbf{Control} & \textbf{$\Delta$ Sensitivity} & \textbf{$\Delta$ Macro-$\mathcal F_1$} & \textbf{Accuracy $p_{\mathrm{adj}}$} \\
\midrule\endhead
\endfoot\endlastfoot
\multicolumn{4}{c}{\textbf{Test}} \\*
MG Only & +7.4 [+0.0, +18.5] & -0.6 [-5.7, +5.0] & 1.000 \\*
TAR Only & +11.1 [+0.0, +22.2] & -0.3 [-6.5, +6.5] & 1.000 \\*
SD Only & +0.0 [-11.1, +11.1] & -3.4 [-8.9, +1.6] & 1.000 \\*
DLN (Simplified) & -3.7 [-11.1, +0.0] & -1.3 [-5.7, +2.2] & 1.000 \\
\midrule
\multicolumn{4}{c}{\textbf{External Test (Fra + Alg)}} \\*
MG Only & +26.7 [+10.0, +43.3] & +10.2 [+3.1, +18.1] & 0.664 \\*
TAR Only & +16.7 [+3.3, +30.0] & +5.6 [+0.3, +12.1] & 1.000 \\*
SD Only & +16.7 [+3.3, +30.0] & +7.5 [+2.3, +14.0] & 0.562 \\*
DLN (Simplified) & +3.3 [+0.0, +10.0] & +5.0 [+1.0, +9.5] & 1.000 \\
\midrule
\multicolumn{4}{c}{\textbf{External Test (USA)}} \\*
MG Only & +47.4 [+26.3, +68.4] & +21.9 [+10.8, +36.0] & 0.094 \\*
TAR Only & +47.4 [+26.3, +68.4] & +21.9 [+10.8, +36.0] & 0.094 \\*
SD Only & +42.1 [+21.1, +63.2] & +20.3 [+9.8, +33.5] & 0.094 \\*
DLN (Simplified) & +10.5 [+0.0, +26.3] & +5.6 [+0.0, +13.0] & 1.000 \\*
\bottomrule
\caption{\sf CNN-minus-control differences under reduced labeling, in percentage points. Brackets give unadjusted 95\% patient-bootstrap intervals. The $p$-values test paired accuracy differences using McNemar\textquotesingle s test, with Holm adjustment across all 24 comparisons under both labeling schemes.}\label{tab:paired-reduced}\\
\end{longtable}\endgroup

Table~\ref{tab:paired-reduced} reports the paired reduced-label comparisons. Across both label schemes, none of the 24 paired accuracy tests is significant after Holm adjustment. The patient-bootstrap intervals quantify uncertainty in sensitivity and macro-F1 differences.

\subsection{CNN-DLN Agreement}

Table~\ref{tab:agreement-reduced} reports patient-level agreement and shared errors. CNN and DLN predictions agree for 97.3\%, 96.6\%, and 96.4\% of the internal, France + Algeria, and USA cohorts, respectively. These fractions measure how often the framework can display a DLN rationale alongside the CNN prediction.

\begin{table}[H]\centering\normalsize
\renewcommand{\arraystretch}{1.3}\setlength{\tabcolsep}{5pt}
\begin{tabular}{lccc}
\toprule
\textbf{Metric} & \textbf{Test} & \textbf{External Test (Fra + Alg)} & \textbf{External Test (USA)} \\
\midrule
Agree & 110 & 141 & 81 \\
Disagree & 3 & 5 & 3 \\
Agree but Wrong & 6 & 8 & 3 \\
Shared FN & 3 & 6 & 3 \\
Shared FP & 3 & 2 & 0 \\
\bottomrule\end{tabular}
\caption{\sf Patient counts for CNN/DLN agreement under reduced labeling. Shared errors count jointly misclassified patients.}
\label{tab:agreement-reduced}
\end{table}

All three T2D patients missed by the CNN are also missed by the DLN in the USA cohort.

\subsection{Medication Subgroups}

Table~\ref{tab:medication-reduced} repeats the medication analysis using reduced labels. In France + Algeria, the model detects 14/18 T2D patients taking no medication and 10/12 taking diabetes medication. The internal no-medication group contains only two T2D patients, both missed. These class counts are needed to interpret the subgroup rates.

\begin{table}[H]\centering\normalsize
\renewcommand{\arraystretch}{1.3}\setlength{\tabcolsep}{5pt}
\begin{tabular}{lcccc}
\toprule
\textbf{Medication Group} & \textbf{Patients (T2D)} & \textbf{FN} & \textbf{Sensitivity} & \textbf{Specificity} \\
\midrule
\multicolumn{5}{c}{\textbf{Test}} \\ \midrule
No Medication & 56 (2) & 2 & 0.0 [0.0, 65.8] & 94.4 [84.9, 98.1] \\
Diabetes Medication & 28 (24) & 2 & 91.7 [74.2, 97.7] & 100.0 [51.0, 100.0] \\
Other / Unresolved & 29 (1) & 0 & 100.0 [20.7, 100.0] & 96.4 [82.3, 99.4] \\
\multicolumn{5}{c}{\textbf{External Test (Fra + Alg)}} \\ \midrule
No Medication & 125 (18) & 4 & 77.8 [54.8, 91.0] & 99.1 [94.9, 99.8] \\
Diabetes Medication & 14 (12) & 2 & 83.3 [55.2, 95.3] & 50.0 [9.5, 90.5] \\
Other / Unresolved & 7 (0) & 0 & --- & 100.0 [64.6, 100.0] \\
\bottomrule\end{tabular}
\caption{\sf CNN performance by recorded medication under reduced labels. Patient counts give T2D counts in parentheses. Sensitivity and specificity are percentages with 95\% Wilson intervals; FN denotes false negatives. A dash indicates no T2D patients in that subgroup.}
\label{tab:medication-reduced}
\end{table}
\subsection{ND/PD Classification}

We repeat the ND/PD evaluation using the CNN trained to distinguish ND from PD under reduced labeling and its corresponding patient partitions. Its patient temperature is fitted on 42 validation patients. The reduced label definition changes this target as well as the T2D task (Table~\ref{tab:ndpd-reduced}).

\begin{table}[H]\centering\normalsize
\renewcommand{\arraystretch}{1.3}\setlength{\tabcolsep}{5pt}
\begin{tabular}{lccc}
\toprule
\textbf{Metric} & \textbf{Test} & \textbf{External Test (Fra + Alg)} & \textbf{External Test (USA)} \\
\midrule
Patients (\textcolor{ForestGreen}{PD} / \textcolor{blue}{ND}) & 86 (38 / 48) & 116 (48 / 68) & 65 (52 / 13) \\
TP / FN & 6 / 32 & 1 / 47 & 0 / 52 \\
TN / FP & 47 / 1 & 68 / 0 & 13 / 0 \\
Accuracy (\%) & 61.6 [51.1, 71.2] & 59.5 [50.4, 68.0] & 20.0 [12.1, 31.3] \\
Sensitivity (\%) & 15.8 [7.4, 30.4] & 2.1 [0.4, 10.9] & 0.0 [0.0, 6.9] \\
Specificity (\%) & 97.9 [89.1, 99.6] & 100.0 [94.7, 100.0] & 100.0 [77.2, 100.0] \\
AUC & 0.740 [0.633, 0.837] & 0.769 [0.680, 0.851] & 0.531 [0.354, 0.695] \\
Raw ECE (\%) & 16.9 & 18.6 & 55.0 \\
Calibrated ECE (\%) & 16.9 & 20.9 & 37.5 \\
\bottomrule\end{tabular}
\caption{\sf Patient-level ND/PD results under reduced labeling. PD is the positive class. Brackets show 95\% Wilson intervals for accuracy, sensitivity, and specificity, and patient-bootstrap intervals for AUC. Calibration is applied to each patient's mean probability across non-overlapping evaluation windows.}
\label{tab:ndpd-reduced}
\end{table}
The reduced-label model detects none of the 52 USA PD patients at the fixed threshold, despite classifying all 13 ND patients correctly.

\subsection{Single-Window and Multi-Window Classification}\label{app:single-window-reduced}

For the reduced-label target (Table~\ref{tab:single-window-reduced}), single-window CNN accuracies are 91.2\%, 92.5\%, and 94.0\% internally, in France + Algeria, and in the USA; multi-window accuracies are 92.9\%, 94.5\%, and 96.4\%. Sensitivity increases from 81.5\%, 76.7\%, and 73.7\% to 85.2\%, 80.0\%, and 84.2\%, respectively. DLN accuracy increases internally and in the USA but decreases in France + Algeria. All comparisons use matched patients within this labeling scheme, with no significant accuracy differences after adjustment across the 12 comparisons. The results characterize this reference target and are not evidence that reduced labeling improves standard-label classification.

\begingroup\normalsize
\renewcommand{\arraystretch}{1.1}\setlength{\tabcolsep}{5pt}
\setlength{\LTcapwidth}{\textwidth}
\begin{longtable}{lcccc}
\multicolumn{5}{c}{\tablename\ \thetable. Single-window and multi-window classification (reduced labels)} \\
\toprule
\textbf{Model} & \textbf{Windows} & \textbf{Accuracy} & \textbf{Sensitivity} & \textbf{Specificity} \\
\midrule\endfirsthead
\multicolumn{5}{c}{\tablename\ \thetable\ (continued)} \\
\toprule
\textbf{Model} & \textbf{Windows} & \textbf{Accuracy} & \textbf{Sensitivity} & \textbf{Specificity} \\
\midrule\endhead
\endfoot\endlastfoot
\multicolumn{5}{c}{\textbf{Test}} \\*
CNN & Single & 91.2 [84.5, 95.1] & 81.5 [63.3, 91.8] & 94.2 [87.1, 97.5] \\*
CNN & Multi & 92.9 [86.6, 96.4] & 85.2 [67.5, 94.1] & 95.3 [88.6, 98.2] \\*
DLN & Single & 88.5 [81.3, 93.2] & 81.5 [63.3, 91.8] & 90.7 [82.7, 95.2] \\*
DLN & Multi & 93.8 [87.8, 97.0] & 88.9 [71.9, 96.1] & 95.3 [88.6, 98.2] \\
\midrule
\multicolumn{5}{c}{\textbf{External Test (Fra + Alg)}} \\*
CNN & Single & 92.5 [87.0, 95.7] & 76.7 [59.1, 88.2] & 96.6 [91.5, 98.7] \\*
CNN & Multi & 94.5 [89.6, 97.2] & 80.0 [62.7, 90.5] & 98.3 [93.9, 99.5] \\*
DLN & Single & 92.5 [87.0, 95.7] & 76.7 [59.1, 88.2] & 96.6 [91.5, 98.7] \\*
DLN & Multi & 91.1 [85.4, 94.7] & 76.7 [59.1, 88.2] & 94.8 [89.2, 97.6] \\
\midrule
\multicolumn{5}{c}{\textbf{External Test (USA)}} \\*
CNN & Single & 94.0 [86.8, 97.4] & 73.7 [51.2, 88.2] & 100.0 [94.4, 100.0] \\*
CNN & Multi & 96.4 [90.0, 98.8] & 84.2 [62.4, 94.5] & 100.0 [94.4, 100.0] \\*
DLN & Single & 89.3 [80.9, 94.3] & 63.2 [41.0, 80.9] & 96.9 [89.5, 99.2] \\*
DLN & Multi & 92.9 [85.3, 96.7] & 73.7 [51.2, 88.2] & 98.5 [91.8, 99.7] \\*
\bottomrule
\caption{\sf Single-window and multi-window patient classification under reduced labels. Values are percentages with 95\% Wilson intervals. Single uses the first stored 96-reading window; Multi aggregates disjoint windows. Both use the same patients and fitted models. DLN denotes the simplified trained rule.}\label{tab:single-window-reduced}\\
\end{longtable}\endgroup\subsection{Training Variability}

We assess reduced-label training variability using the primary seed 42 and two further seeds, 43 and 44, with the same architecture, patient partitions, optimizer, and decision threshold. These runs select the checkpoint with the lowest validation loss and form a separate sensitivity analysis using non-overlapping evaluation windows. Differences from the primary model reflect checkpoint selection as well as the seed.

Across these fits, internal-test accuracy ranges from 85.8-91.2\%, France + Algeria accuracy from 90.4-93.2\%, and USA accuracy from 96.4-97.6\%. External sensitivity ranges from 80.0-83.3\% and 84.2-89.5\%, respectively. These ranges describe variation across three fits, not patient confidence intervals. We report all seeds without selecting a best run or forming an ensemble.

\end{document}